\documentclass{article}
\usepackage{main}

\usepackage{booktabs}
\usepackage{graphicx}
\usepackage{enumitem}
\setlist[itemize]{leftmargin=1.4em}
\setlist[enumerate]{leftmargin=1.4em}
\usepackage{wrapfig}
\usepackage{capt-of}
\usepackage{float}
\usepackage{color}
\usepackage{soul}
\usepackage{xcolor}

\usepackage{microtype}
\usepackage{amsmath}
\usepackage{amssymb}
\usepackage{colortbl}
\usepackage[utf8]{inputenc}
\definecolor{lightgray}{rgb}{0.9,0.9,0.9}
\usepackage{caption}
\usepackage{subcaption}
\usepackage{xcolor}
\usepackage{setspace}
\usepackage{url}
\usepackage{multirow}
\usepackage{colortbl}
\usepackage{tabularx}
\usepackage{blindtext}
\usepackage{pgfplots}
\pgfplotsset{compat=1.18}
\usepackage{tikz}
\usetikzlibrary{er,positioning,bayesnet}
\usepackage{makecell}
\usepackage{siunitx}
\usepackage{nicefrac}
\usepackage{tocloft}
\usepackage{listings}
\usepackage[raster,skins,breakable]{tcolorbox}
\usepackage{xltabular}
\usepackage{adjustbox}
\usepackage{xurl}

\makeatother

\usepackage{xspace}

\usepackage{xcolor}
\usepackage{dashrule}

\definecolor{systembg}{HTML}{daeced}
\definecolor{userbg}{HTML}{EEEEEE}
\definecolor{darkblue}{HTML}{00008B}
\colorlet{insert}{darkblue}

\newtcolorbox{promptbox}[1]{%
    colback=#1, colframe=userbg,
    boxrule=0pt,
    arc=0pt,
    left=2pt,right=2pt,top=2pt,bottom=2pt,
    breakable,
    width=\textwidth,
    before skip=0pt,
    after skip=0pt
}

\usepackage{xcolor}  

\definecolor{CustomImageBlue}{HTML}{4169E1}

\newtcolorbox{redbox}[1]{%
  enhanced,
  colback=red!2, colframe=red!55!black, boxrule=0.7pt, arc=2pt,
  left=6pt, right=6pt, top=4pt, bottom=4pt,
  title=\textbf{#1}, coltitle=white, colbacktitle=red!55!black,
  fonttitle=\bfseries\small
}

\newtcolorbox{greenbox}[1]{%
  enhanced,
  colback=green!2, colframe=green!45!black, boxrule=0.7pt, arc=2pt,
  left=6pt, right=6pt, top=4pt, bottom=4pt,
  title=\textbf{#1}, coltitle=white, colbacktitle=green!55!black,
  fonttitle=\bfseries\small
}

\makeatletter
  \newcommand\figcaption{\def\@captype{figure}\caption}
  \newcommand\tabcaption{\def\@captype{table}\caption}
\makeatother

\newcommand{\dalgshifted}{\raisebox{0.5\depth}{$\downarrow$}}

\definecolor{backred}{RGB}{255, 190, 190}
\definecolor{backblue}{RGB}{210, 230, 250}
\definecolor{verylightgray}{gray}{0.95} 
\definecolor{backorange}{RGB}{255, 230, 204}
\definecolor{backyellow_soft}{RGB}{255, 252, 51}

\definecolor{myred}{RGB}{192,0,0}
\definecolor{mygreen}{RGB}{88,142,49}

\definecolor{verylightgray}{gray}{0.95} 
\definecolor{tong}{RGB}{152, 1, 0}

\definecolor{mygray}{gray}{.9}
\definecolor{mylinkcolor}{RGB}{115,194,251}

\usepackage{ulem}  

\definecolor{iccvblue}{rgb}{0.21,0.49,0.74}
\definecolor{myblue}{HTML}{486ED7}
\definecolor{yuangreen}{RGB}{0,204,112}
\definecolor{softgreen}{RGB}{24,140,82}
\definecolor{keyinsightbg}{RGB}{28,45,80}
\definecolor{brandgray}{RGB}{228,228,228}

\newtcolorbox{keyinsight}{
  enhanced,
  colback=white,
  colframe=softgreen,
  boxrule=0.8pt,
  arc=3pt,
  left=8pt, right=8pt, top=2pt, bottom=6pt,
  title={\textbf{\color{white} Key Insight}},
  coltitle=white,
  colbacktitle=softgreen,
  fonttitle=\normalsize\bfseries,
  toptitle=3pt,
  bottomtitle=3pt,
  fontupper=\normalsize,
}

\usepackage{marvosym}

\definecolor{deepred}{RGB}{152, 1, 0}
\definecolor{grey1}{RGB}{96, 101, 102}
\hypersetup{
    colorlinks=true,
    linkcolor=softgreen,
    filecolor=magenta,
    urlcolor=softgreen,
    citecolor=softgreen,
}

\tcbset{
    challenges/.style={
    colback=gray!5!white, 
        colframe=white, 
        boxrule=0.5mm, 
        left=1mm, 
        right=1mm, 
        top=1mm, 
        bottom=1mm, 
        arc=3mm, 
        boxsep=3mm,
        drop shadow={black!50!white}, 
        enhanced,
        overlay={
            \node[fill=cyan!70!black, text=white, rounded corners=1mm, font=\bfseries\scriptsize, inner sep=1mm] 
            at (frame.north west) 
            [xshift=8mm, yshift=-0mm] {Challenges};
            }
    }
}

\tcbset{
    insights/.style={
    colback=gray!5!white, 
        colframe=white, 
        boxrule=0.5mm, 
        left=1mm, 
        right=1mm, 
        top=1mm, 
        bottom=1mm, 
        arc=3mm, 
        boxsep=3mm,
        drop shadow={black!50!white}, 
        enhanced,
        overlay={
            \node[fill=orange!70!black, text=white, rounded corners=1mm, font=\bfseries\scriptsize, inner sep=1mm] 
            at (frame.north west) 
            [xshift=8mm, yshift=-0mm] {Insights};
            }
    }
}

\usepackage{graphicx}
\usepackage{caption}
\usepackage{subcaption}

\usepackage{color,xcolor}
\usepackage{epsfig}
\usepackage{inconsolata}
\usepackage{graphicx}
\usepackage{microtype}
\usepackage{bbm}
\usepackage{bm}
\usepackage{graphicx}
\usepackage{subcaption}
\usepackage{adjustbox}
\usepackage{multirow}

\usepackage{tikz}
\usetikzlibrary{arrows}

\usepackage{listings}
\usepackage{esdiff}
\usepackage{lastpage}
\usepackage{pgf}

\usepackage{pifont}
\usepackage{tabularx}
\usepackage{adjustbox}
\usepackage{array}
\newcolumntype{H}{>{\setbox0=\hbox\bgroup}c<{\egroup}@{}}
\usepackage{booktabs}
\usepackage{colortbl}
\usepackage{float}
\usepackage{wrapfig}
\usepackage{hhline}
\usepackage{multirow}
\usepackage{numprint}
\usepackage{makecell}

\usepackage{amsmath,amsfonts,amsthm,amssymb}
\usepackage{mathtools}
\usepackage{bm}
\usepackage{nicefrac}
\usepackage{dsfont}

\usepackage{amsmath} 
\usepackage{amssymb} 

\usepackage{enumitem}
\setlist{nosep}

\usepackage{tocloft}

\usepackage{bbding}   

\usepackage{titlesec}

\usepackage[page]{appendix}
\usepackage[hang,flushmargin]{footmisc}

\newtcbox{\hlredtabA}{on line, box align=base, colback=red!10, colframe=white, size=fbox, arc=3pt, 
  before upper=\strut, top=-2pt, bottom=-4pt, left=-2pt, right=-2pt, boxrule=0pt}

\newtcbox{\hlredtabB}{on line, box align=base, colback=green!10, colframe=white, size=fbox, arc=3pt, 
  before upper=\strut, top=-2pt, bottom=-4pt, left=-2pt, right=-2pt, boxrule=0pt}

\newtcbox{\hlredtabC}{on line, box align=base, colback=yellow!50, colframe=white, size=fbox, arc=3pt, 
  before upper=\strut, top=-2pt, bottom=-4pt, left=-2pt, right=-2pt, boxrule=0pt}

\newtcbox{\hlredtabDA}{on line, box align=base, colback=red!10, colframe=white, size=fbox, arc=3pt, 
  before upper=\strut, top=-2pt, bottom=-4pt, left=-2pt, right=-2pt, boxrule=0pt} 
\newtcbox{\hlredtabDB}{on line, box align=base, colback=red!20, colframe=white, size=fbox, arc=3pt, 
  before upper=\strut, top=-2pt, bottom=-4pt, left=-2pt, right=-2pt, boxrule=0pt} 
\newtcbox{\hlredtabDC}{on line, box align=base, colback=red!30, colframe=white, size=fbox, arc=3pt, 
  before upper=\strut, top=-2pt, bottom=-4pt, left=-2pt, right=-2pt, boxrule=0pt} 
\newtcbox{\hlredtabDD}{on line, box align=base, colback=red!40, colframe=white, size=fbox, arc=3pt, 
  before upper=\strut, top=-2pt, bottom=-4pt, left=-2pt, right=-2pt, boxrule=0pt} 
\newtcbox{\hlredtabDE}{on line, box align=base, colback=red!50, colframe=white, size=fbox, arc=3pt, 
  before upper=\strut, top=-2pt, bottom=-4pt, left=-2pt, right=-2pt, boxrule=0pt} 
\newtcbox{\hlredtabDF}{on line, box align=base, colback=red!60, colframe=white, size=fbox, arc=3pt, 
  before upper=\strut, top=-2pt, bottom=-4pt, left=-2pt, right=-2pt, boxrule=0pt} 

\newcommand{\dabA}[1]{\hlredtabDA{\normalsize \dalgshifted{#1}}} 
\newcommand{\dabB}[1]{\hlredtabDB{\normalsize \dalgshifted{#1}}} 
\newcommand{\dabC}[1]{\hlredtabDC{\normalsize \dalgshifted{#1}}} 
\newcommand{\dabD}[1]{\hlredtabDD{\normalsize \dalgshifted{#1}}} 
\newcommand{\dabE}[1]{\hlredtabDE{\normalsize \dalgshifted{#1}}} 
\newcommand{\dabF}[1]{\hlredtabDF{\normalsize \dalgshifted{#1}}} 

\newcommand{\ColorValue}[1]{
    \pgfmathparse{#1}
    \ifdim\pgfmathresult pt>50pt
        \dabF{#1\%}
    \else
        \ifdim\pgfmathresult pt>40pt
            \dabE{#1\%}
        \else
            \ifdim\pgfmathresult pt>30pt
                \dabD{#1\%}
            \else
                \ifdim\pgfmathresult pt>20pt
                    \dabC{#1\%}
                \else
                    \ifdim\pgfmathresult pt>10pt
                        \dabB{#1\%}
                    \else
                        \ifdim\pgfmathresult pt>0pt
                            \dabA{#1\%}
                        \fi
                    \fi
                \fi
            \fi
        \fi
    \fi
}

\theoremstyle{definition}

\usepackage{graphicx}
\usepackage{amsmath, amssymb}
\usepackage{booktabs}
\usepackage{multirow}
\usepackage{algorithm}
\usepackage{algpseudocode}
\usepackage{pifont}

\usepackage{bbm}
\usepackage{tikz}
\newlength{\barwidth}
\usepackage{lipsum}

\newcommand\blfootnote[1]{%
  \begingroup
  \renewcommand\thefootnote{}\footnote{#1}%
  \addtocounter{footnote}{-1}%
  \endgroup
}

\usepackage{hyperref}
\usepackage{CJKutf8}

\title{From Relevance to Utility: Yuanbao Search for LLM Agents}

\author{%
\parbox{0.95\textwidth}{\centering
\makebox[0.95\textwidth][s]{\mbox{Yu Lu}$^{1}$, \mbox{Lixin Zou}$^{2,\dagger}$, \mbox{Jane Xi}$^{1}$, \mbox{Kailin Jiang}$^{1}$, \mbox{Haiming Xu}$^{1}$, \mbox{Dujun Qing}$^{1}$, \mbox{Yangqi Chen}$^{1}$}\\
\makebox[0.95\textwidth][s]{\mbox{Hui Xu}$^{1}$, \mbox{Qiaolin Xia}$^{1}$, \mbox{Yi Zhang}$^{1}$, \mbox{Qianwen Ma}$^{1}$, \mbox{Shuang Zeng}$^{1}$, \mbox{Wen Wang}$^{1}$, \mbox{Zuowei Zhu}$^{1}$}\\
\makebox[0.95\textwidth][s]{\mbox{Anfeng Cheng}$^{1}$, \mbox{Fuyong Zhu}$^{1}$, \mbox{Reeds Li}$^{1}$, \mbox{Hao Wang}$^{1}$, \mbox{Haijin Liang}$^{1}$, \mbox{Haibo Shi}$^{1,\dagger}$}\\[4pt]
\small $^{1}$Tencent Inc. \quad $^{2}$Wuhan University\\[2pt]
\small \{\texttt{luyuresearch@foxmail.com, zoulixin@whu.edu.cn, haiboshi@outlook.com}\}
}}

\begin{document}

\maketitle
\blfootnote{$^{\dagger}$Corresponding authors.}

\begin{abstract}

Yuanbao Search is a Tencent-built search engine designed for LLM agents rather than human browsing. Conventional search systems primarily optimize human-centric relevance and interaction signals, which are not directly aligned with the utility of retrieved documents for downstream LLM generation. To bridge this gap, we unify retrieval, ranking, and document selection under a single Query-Specific Rubric. The rubric is produced by a coarse-to-fine pipeline at scale and defines utility for individual documents and for document sets. A Labeler predicts document utility for retrieval and ranking. A fixed evaluator uses the same rubric to score sets during training of an offline selection teacher, whose selections supervise the online Gist Selector through distillation. Alignment alone is not sufficient, because long-document ranking and set selection must also fit the serving budget. FineGist compresses each document into a segment-level Gist memory that is computed offline, frozen after multi-task pre-training, and reused across queries, and hierarchical KV reuse substantially reduces document-side storage. The Gist Selector compresses each candidate into a few Gist states and reads a compact candidate pool before choosing a set. Both stages stay within the production latency budget, and the compressed ranker remains close to the uncompressed upper bound. Deployed in Yuanbao Search, the pipeline improves end-to-end answer quality by 11.30\% over the online production baseline.

\end{abstract}

\newpage

\markright{Contents}
\tableofcontents

\clearpage
\section{Introduction}
\label{sec:introduction}

Over the past decades, web search has converged on a modular cascade of retrieval, ranking, and selection that keeps computation within serving budgets by applying increasingly expensive models to progressively smaller candidate pools~\citep{robertson2009probabilistic,liu2009ltr,karpukhin2020dpr,wang2011cascade}. Recently, advances in AI have brought two changes to web search. First, the consumer of web search has changed from a human who scans a ranked list to an LLM agent that turns a document set into an answer~\citep{lewis2020rag}, a setting we refer to as agentic search. In this setting, the agent formulates or refines queries, invokes search tools, and consumes the retrieved documents as evidence~\citep{yao2023react}. Unlike a human, it cannot discard what it receives; it must answer from that evidence within a fixed context and inference budget~\citep{liu2024lostmiddle,shi2023distracted}. Answer quality therefore depends not only on the relevance of individual documents, but also on whether the evidence set as a whole covers the query's requirements with authoritative and fresh evidence, free of conflict and redundancy~\citep{SetR,Rank4Gen,wang2025infogainrag}. Second, the models inside this cascade have grown with the same advances in LLMs. Ranking and selection have moved from BERT cross-encoders and fixed top-$k$ cutoffs to LLM rerankers and selectors that read full documents, draw on parametric knowledge for multi-hop reasoning, and compare candidates jointly~\citep{sun2023rankgpt,ma2023rankllama,SetR,Rank4Gen}. Quality now scales with model size and with the number of documents a model reads at once~\citep{qin2024pairwise,Rank4Gen}, and both levers cost latency and memory: a reranker must encode every candidate and retain its KV cache~\citep{vaswani2017attention} for cross-document comparison, and a selector must condition on the full candidate pool before choosing a subset~\citep{SetR}. Cost therefore grows with document length and candidate count, so a stronger model helps only if the stage can still fit within the latency and memory budget of online search~\citep{zou2021pretrained}.
\label{subsec:paradigm-shift}

Towards these ends, recent research falls into two topics: the utility of evidence for generation and the inference cost of large models in search.

\paragraph{Utility of evidence.}
The utility of evidence measures how well a document set supplies what the generator needs to answer the query. Work on this topic has followed two lines, defining what makes a set valuable and constructing selectors to assemble it. On the definition side, information-gain and diversity objectives formalize document contributions to set utility~\citep{wang2025infogainrag,carbonell1998mmr}, and rubric-based evaluation derives query-specific criteria for verifying evidence~\citep{farzi2024rubric,hashemi2024rubric,es2024ragas,saadfalcon2024ares}. These definitions can score a set but cannot train the pipeline that builds it. Rubrics have since become training signals for LLM training~\citep{gunjal2025rar,liu2025openrubrics}, but these uses remain stage-local. On the construction side, LLM rerankers and set selectors improve set quality~\citep{sun2023rankgpt,ma2023rankllama,SetR,Rank4Gen}, and compression shortens the evidence passed to the generator~\citep{jiang2023llmlingua,longllmlingua}. These methods operate after retrieval and leave it untouched. Existing methods apply rubrics at a single stage; to our knowledge, none carries one rubric from retrieval through ranking to selection, so the retrieval and ranking stages that feed a selector remain optimized for pointwise relevance, not set-level utility.

\paragraph{Inference cost.}
Inference cost is the online computation and memory that large models add to search, dominated in LLM reranking by encoding long documents and storing their KV caches. Existing work reduces this cost at three levels. Text-level compression shortens the input via summarization or token pruning~\citep{sumrank,jiang2023llmlingua,longllmlingua}, but it can only delete tokens, not fuse them, so query-specific signals are lost at encoding time. Model-level compression shrinks the model via distillation~\citep{gu2024minillm}, quantization, or pruning, but sacrifices the reasoning capability that distinguishes LLM rerankers. Representation-level compression operates on hidden states. Post-hoc KV management, such as paged allocation~\citep{kwon2023pagedattention} or bounded attention windows~\citep{xiao2024streamingllm}, reduces memory but not the computation of the document cache; learned compression produces compact representations directly~\citep{mu2023gisttokens,chevalier2023autocompressors}. A Gist memory inserts a few learnable virtual tokens before the document; an asymmetric attention mask lets them attend to every document token while blocking the reverse, so the document information is forced into their activations, and only their KV states are retained. The memory therefore keeps the gist of the document rather than its text, and it can be computed offline once per document. Gist-based compression achieves the highest compression ratios, yet the existing pipeline remains insufficient for long-document reranking within the online budget while preserving ranking quality.

These limitations pose two challenges for agentic search. Aligning utility across stages is difficult because retrieval and ranking score individual documents, while selection judges the evidence those documents provide together. Both judgments must serve the same query-specific evidence needs. Online efficiency is also a challenge. Ranking needs to identify useful evidence in long documents, while selection needs to compare multiple candidates jointly. Using the full text for both tasks is costly under online latency and memory constraints.

To this end, we build the pipeline around a single query-specific rubric. The rubric decomposes each query into weighted main criteria and atomic statements and defines utility for both documents and document sets. Every pipeline stage is aligned to this definition. A document-level Labeler, trained with SFT and query-grouped RL, predicts continuous utility together with coverage, authority, freshness, and content-quality components, and its predictions supervise retrieval and ranking. At the set level, a fixed evaluator scores candidate sets against the rubric. These scores train an offline teacher whose selections supervise the Gist Selector through distillation. We use a utility-aligned embedding model for recall and pre-ranking and a five-head Qwen3-4B model for ranking. Efficiency is addressed inside ranking and selection. FineGist, the ranker's document memory, compresses each document into a segment-level Gist memory pre-trained with multi-task objectives, freezes that memory so ranker updates do not require re-encoding the corpus, and shares one KV representation across the adjacent layers of each group. The Gist Selector likewise compresses each candidate into four gist tokens before joint selection, so it reads the top 50 candidates and selects a set within the agent's context budget.
We evaluate the framework through component-level studies and production evaluation in \mbox{Tencent} Yuanbao Search; the component studies cover rubric quality, document-level utility supervision, retrieval performance, FineGist's quality and efficiency, and set-level selection against fixed-cutoff, rejection-sampling, reinforcement-learning, and existing set-selection baselines. Deployed in Yuanbao Search, the pipeline improves end-to-end answer quality by 11.30\% over the online production baseline.

In summary, this work contributes to utility-aligned production search.
\begin{itemize}
    \item \textbf{Query-Specific Rubrics and Supervision.} We introduce a query-conditioned rubric that defines both document utility and set utility. The Labeler predicts document utility, and the Rubric-Conditioned Evaluator scores sets during offline teacher training.
    \item \textbf{Rubric-Aligned Training Pipeline.} We train retrieval, ranking, and selection with one rubric-derived utility signal. The retrieval model is trained with utility-supervised InfoNCE, pairwise ordering, and candidate-distribution distillation, the Qwen3-4B ranker with five-head multi-task learning, and the Gist Selector by distilling the set-level teacher.
    \item \textbf{Gist-Based Ranking and Selection.} We apply Gist-based compression to ranking and selection. FineGist, our Gist-based ranker, compresses each document into segment-level Gist memory, and the Gist Selector compresses each candidate into four gist tokens. FineGist is pre-trained with compression objectives and then fine-tuned for ranking, and the Gist Selector is initialized with auxiliary compression objectives and trained by distillation from the set-level teacher. These structural and training optimizations improve ranking and selection quality while cutting storage and serving cost.
    \item \textbf{Production Evaluation.} Deployed in Yuanbao Search, the pipeline improves end-to-end answer quality by $11.30\%$ over the online production baseline.
\end{itemize}

\section{System Overview}
\label{sec:system-overview}

\begin{figure}[H]
\centering
\captionsetup{font=small}
\includegraphics[width=\textwidth]{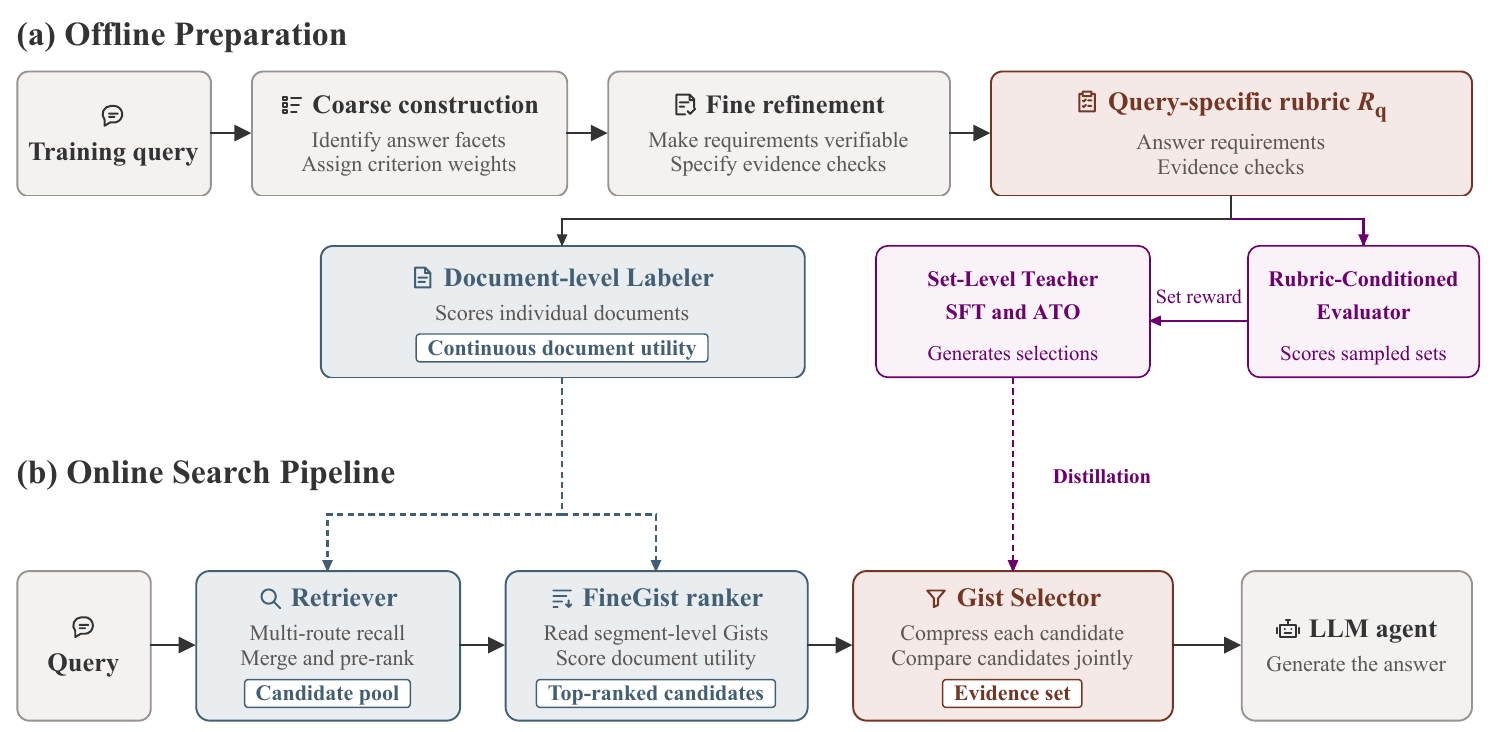}
\caption{Architecture of Yuanbao Search. \textbf{(a) Offline preparation.} The rubric guides document labeling and provides the criteria for evaluating the teacher's selections. The trained teacher supplies targets for distilling the Gist Selector. \textbf{(b) Online search.} The retriever, FineGist ranker, and Gist Selector assemble the evidence set. Dashed arrows indicate offline supervision or the transfer of trained models.}
\label{fig:architecture}
\end{figure}

Yuanbao Search is deployed as the search component of a larger LLM agent~\citep{lewis2020rag}. The agent submits a query~\citep{yao2023react}, and the search system returns a compact document set that the agent uses to generate the answer, in the retrieve-then-generate pattern of retrieval-augmented language models~\citep{guu2020realm,izacard2021fid,borgeaud2022retro}. The system is therefore optimized not for a ranked list that a human inspects, but for the support that a small set of documents provides to the final answer. As shown in Figure~\ref{fig:architecture}, the online pipeline retrieves, ranks, and selects documents to provide an evidence set for each query. The offline pipeline derives supervision from query-specific rubrics and trains the models used online.

\paragraph{Online Search Pipeline.}
\phantomsection
\label{sec:online-serving}
For each query, the retriever gathers candidates through lexical matching, dense retrieval, and query rewriting. Dense retrieval uses single-vector representations to recall documents from the full corpus. After the results from all routes are merged and deduplicated, multi-vector matching provides a finer-grained preliminary ranking within the merged pool. FineGist then assesses how useful each candidate is for answering the query. It reads compact segment-level representations instead of the full documents, and its utility head supplies the score used to order candidates. The auxiliary heads for coverage, authority, freshness, and content quality are used only during training. The highest-ranked documents pass to the Gist Selector, which compresses each candidate and compares the resulting representations jointly. Two documents can rank highly on their own yet provide the same evidence, so the selector considers what each document contributes in relation to the other candidates. It returns the selected evidence set to the agent for answer generation.

\paragraph{Offline Preparation.}
For each training query, coarse construction identifies and weights the main requirements. Fine refinement turns them into verifiable criteria and evidence checks. The resulting rubric $R_q$ defines utility for individual documents and document sets. The Labeler provides continuous utility scores for retrieval and ranking and auxiliary labels for the ranker. On the set side, the Rubric-Conditioned Evaluator scores candidate sets to train the offline set-level teacher. The trained teacher supplies selections for distilling the Gist Selector. Online search uses the trained models, the retrieval index and document vectors, and the ranker's precomputed representations. The rubric, Labeler, evaluator, and teacher remain offline.

\paragraph{Contrast with Relevance-Oriented Pipelines.}
A conventional relevance-oriented pipeline~\citep{robertson2009probabilistic,xiong2021ance,thakur2021beir} runs the same three-stage cascade. Table~\ref{tab:rag-comparison} compares the two pipelines.

\begin{table}[H]
\centering
\caption{Yuanbao Search versus a relevance-oriented pipeline.}
\label{tab:rag-comparison}
\footnotesize
\renewcommand{\arraystretch}{1.1}
\setlength{\tabcolsep}{6pt}
\begin{tabularx}{\textwidth}{@{}>{\raggedright\arraybackslash\bfseries}p{3.2cm} >{\raggedright\arraybackslash}X >{\raggedright\arraybackslash}X@{}}
\toprule
\rowcolor{gray!15}
\textbf{Dimension} & \textbf{Relevance-oriented pipeline} & \textbf{Yuanbao Search} \\
\midrule
Use of results & Ranked-list inspection and manual synthesis & LLM answer generation from compact evidence \\
\rowcolor{gray!8}
Retrieval supervision & Relevance- or interaction-based proxy signals & Continuous document-level utility scores from the Labeler \\
Ranking objective & Relevance optimization with pairwise or listwise objectives & Multi-objective ranking with utility and auxiliary scoring heads \\
\rowcolor{gray!8}
Selection strategy & Fixed-size truncation without learned selection & Joint selection distilled from a rubric-trained teacher \\
\bottomrule
\end{tabularx}
\end{table}

A conventional relevance-oriented pipeline learns from relevance or interaction signals and selects a fixed number of top-ranked documents. Yuanbao Search uses rubric-derived document utility for retrieval and ranking, and learns set selection from an offline teacher trained with rubric-based rewards.

\section{Rubric-Based Supervision}
\label{sec:label-generation}

The query-specific rubric defines document utility $U(q,d)$ and set utility $U(q,S)$. The Labeler predicts document utility for retrieval and ranking. Rubric-based set rewards train an offline teacher whose selections supervise the online Gist Selector.

\subsection{Query-Specific Rubric Definition}
\label{sec:rubric-framework}

The rubric specifies what an answer should cover, which defects it should avoid, and what counts as suitable evidence. The same criteria are used to score individual documents and document sets.

\subsubsection{Rubric Definition}
\label{subsec:design-rubric}

\begin{figure}[H]
\centering
\includegraphics[width=\textwidth]{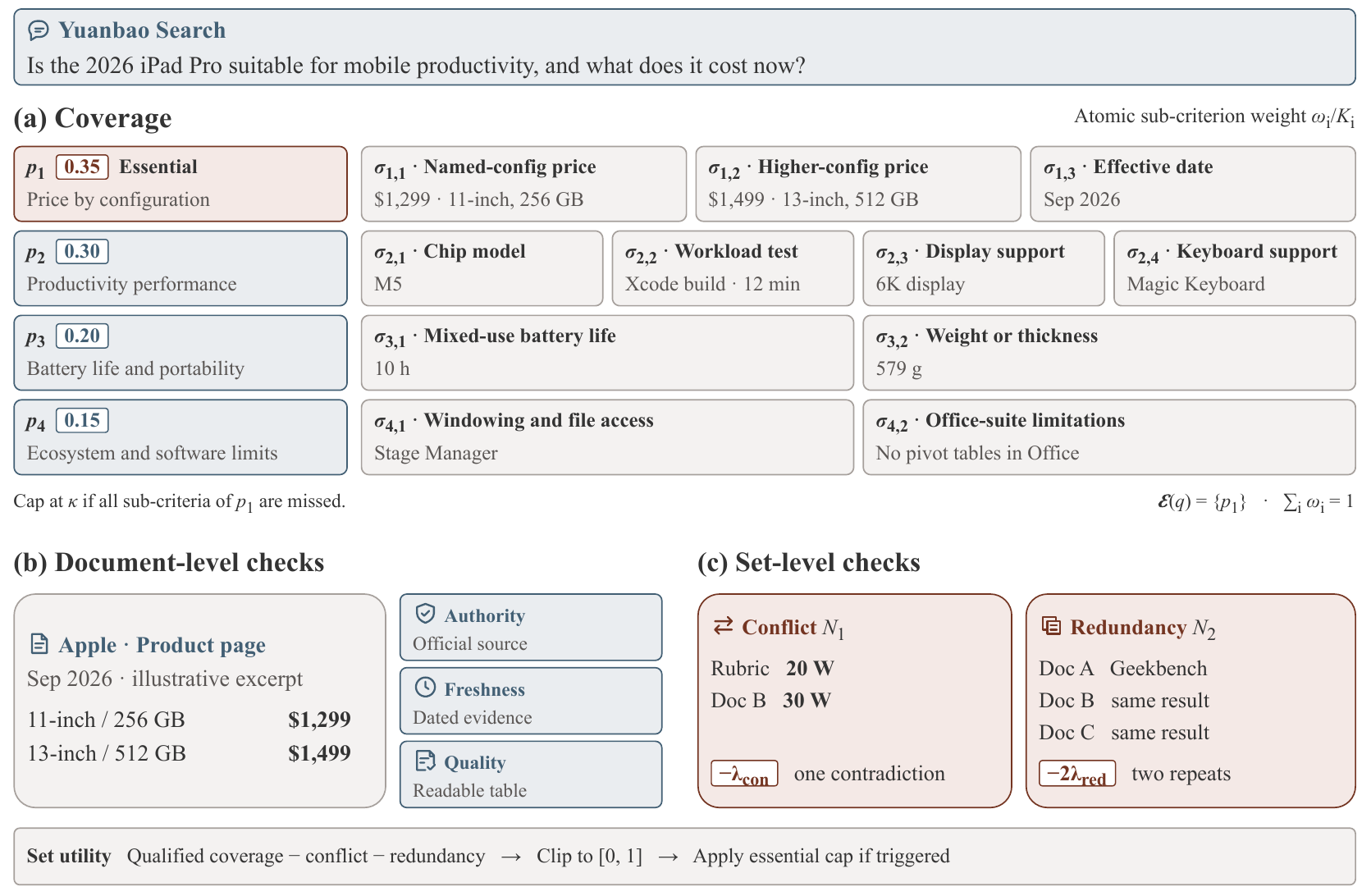}
\caption{Structure of the query-specific rubric for the running example. Coverage decomposes the query into weighted main criteria and atomic sub-criteria; document-level and set-level checks capture evidence quality and interactions, respectively. Weights and case values are illustrative.}
\label{fig:rubric_overview}
\end{figure}

\paragraph{Rubric in Search.}
A query-specific rubric $R_q$ specifies the information an answer should provide and the defects it should avoid. A price query calls for a current figure, whereas a question about a product's operation calls for an explanation of its mechanism. The positive criteria $R_q^+=\{p_1,\dots,p_I\}$ state what the answer should cover. The negative criteria $R_q^-=\{N_1,\dots,N_J\}$ identify defects to penalize. Each positive criterion is divided into independently verifiable sub-criteria so that evidence can be checked against individual statements. A criterion $p_i$ carries weight $\omega_i\in(0,1]$, with $\sum_i\omega_i=1$. Its weight is divided equally among its $K_i$ sub-criteria $\sigma_{i,k}$, giving each a weight of $\omega_{i,k}=\omega_i/K_i$. The rubric can specify authority and freshness requirements for each sub-criterion. It also marks a subset $\mathcal{E}(q)\subseteq R_q^+$ as essential. A high weight makes a criterion count for more, while the essential designation flags criteria whose complete omission triggers a cap. In the iPad Pro example in Figure~\ref{fig:rubric_overview}, current price has the highest weight and is marked as essential because the query explicitly asks for it. Performance, battery life, and ecosystem are additional positive criteria. Conflicting claims about charging wattage and repeated coverage of the same benchmark illustrate the defects recorded by the negative criteria.

\subsubsection[Document-Level Utility]{Document-Level Utility}
\label{subsec:document-rubric}
Retrieval and ranking need a utility score for each document. The score starts with the rubric requirements the document satisfies and adjusts for the source's authority, the age of the evidence, and the usability of the text.

\paragraph{Coverage.}
Document coverage sums the weights of the sub-criteria that a single document satisfies. For each sub-criterion $\sigma_{i,k}$, the evaluator assigns $s_{i,k}(d)=1$ if document $d$ satisfies it and $0$ otherwise. Coverage is the weighted sum of these judgments,
\begin{equation}
C(q,d)=\sum_{i=1}^{I}\sum_{k=1}^{K_i}\omega_{i,k}\,s_{i,k}(d),
\qquad \omega_{i,k}=\frac{\omega_i}{K_i}.
\label{eq:rubric-utility}
\end{equation}
Because the sub-criterion weights sum to one, $C(q,d)\in[0,1]$.

A document can cover several parts of a query and still miss an essential criterion. If there is an essential criterion $p_i\in\mathcal{E}(q)$ for which the document satisfies no sub-criteria, we cap its coverage at $\kappa\in[0,1]$, giving
\begin{equation}
\widetilde{C}(q,d)=\begin{cases}\min\!\big(C(q,d),\,\kappa\big), & \exists\,p_i\in\mathcal{E}(q)\text{ with }\sum_{k=1}^{K_i}s_{i,k}(d)=0,\\[2pt] C(q,d), & \text{otherwise}\end{cases}.
\label{eq:hard-gate}
\end{equation}
In the iPad Pro example, the specialist review covers office workloads, battery life, and ecosystem, but provides no evidence for the essential price criterion. Its coverage therefore cannot exceed $\kappa$, even if it satisfies all other criteria.

\paragraph{Authority.}
Authority depends on the source's standing in the domain of the query. Early link-based ranking used the web link graph as a ranking signal~\citep{kleinberg1999authoritative}. Topic-Sensitive PageRank used the query topic to adjust a page's link-based importance score~\citep{haveliwala2002topicsensitive}. Our rubric assigns each source a tier based on its standing in the relevant domain. For the iPad Pro's official price, Apple's pricing page belongs to a higher tier than a third-party summary. For real-world battery life, a specialist review that reports its test conditions and results can also qualify for a high tier. We assess the author separately from the host, since the same site can carry official statements, expert commentary, and unsigned summaries. We write $\mathrm{tier}(d)=t$ when the source of document $d$ belongs to tier $t$. The query's need for authoritative evidence determines the bonus $\beta_t(q)\in[0,1]$ assigned to that tier. For a coverage threshold $\theta_{\mathrm{cov}}\le 1$, the authority bonus is
\[
b_{\mathrm{auth}}(q,d)=
\begin{cases}
\beta_{\mathrm{tier}(d)}(q), & \widetilde{C}(q,d)\ge\theta_{\mathrm{cov}},\\
0, & \text{otherwise}
\end{cases}.
\]
We set $\theta_{\mathrm{cov}}>\kappa$ so that a document that entirely misses an essential criterion receives no authority bonus.

\paragraph{Freshness.}
Freshness measures how current a document's evidence is for the query. An official Apple page can be newly published and still quote last year's iPad Pro price. We measure the age $a$ of the evidence in days at query time, using the date of the information itself when the text provides it and the publication date otherwise. For query $q$, $\tau_q>0$ is the age at which the freshness score $s_{\mathrm{fresh}}(q,d)$ falls to $0.5$. If neither date is available, we treat the evidence as older than $\tau_q$. The freshness multiplier $f_{\mathrm{fresh}}(q,d)$ is the fraction of capped coverage retained after accounting for staleness. The query's sensitivity to stale evidence, $\rho_q\in[0,1]$, sets the maximum fraction of capped coverage that can be lost. We compute the score and multiplier as
\begin{equation}
\begin{aligned}
s_{\mathrm{fresh}}(q,d)
&=\max\!\biggl(0,\,1-\frac{a}{2\tau_q}\biggr),\\
f_{\mathrm{fresh}}(q,d)
&=1-\rho_q\bigl(1-s_{\mathrm{fresh}}(q,d)\bigr).
\end{aligned}
\end{equation}
The freshness multiplier $f_{\mathrm{fresh}}(q,d)$ ranges from $1-\rho_q$ to $1$. Evidence of age zero leaves capped coverage unchanged. At $2\tau_q$ days or more, the freshness score is zero and the document retains a fraction $1-\rho_q$ of its capped coverage.

\paragraph{Quality.}
A reliable source and a recent date do not make a document usable if its text is unreadable or internally inconsistent. The evaluator reads the document text and applies a fixed list of fatal-flaw checks, such as garbled text, unreadable machine translation, too little readable content, or internal contradictions. A triggered check sets the quality veto $v_{\mathrm{qual}}(d)$ to 0; otherwise $v_{\mathrm{qual}}(d)=1$.

\paragraph{Combined document utility.}
To score a document, we scale its capped coverage $\widetilde{C}(q,d)$ by the freshness multiplier $f_{\mathrm{fresh}}(q,d)$, add the authority bonus $b_{\mathrm{auth}}(q,d)$, and clip the result to $[0,1]$. The quality veto $v_{\mathrm{qual}}(d)$ sets the final score to zero if the document has a fatal flaw.
\begin{equation}
U(q,d)=v_{\mathrm{qual}}(d)\cdot\mathrm{clip}\big(\widetilde{C}(q,d)\cdot f_{\mathrm{fresh}}(q,d)+b_{\mathrm{auth}}(q,d),\,0,\,1\big).
\label{eq:doc-utility-full}
\end{equation}
Here $\mathrm{clip}(z,0,1)=\min(\max(z,0),1)$, which keeps $U(q,d)$ in $[0,1]$ even when the authority bonus pushes the sum above $1$. In the iPad Pro example, the specialist review omits the price, so $\widetilde{C}(q,d)\le\kappa<\theta_{\mathrm{cov}}$ and the review receives no authority bonus, $b_{\mathrm{auth}}(q,d)=0$. Since $f_{\mathrm{fresh}}(q,d)\le 1$, the final utility also satisfies $U(q,d)\le\kappa$.

The continuous score provides supervision for retrieval and ranking. For comparability with our historical relevance annotations, we also compute a four-level quantization $l(q,d)$ onto their scale, with cut points calibrated against how annotators used it.

\subsubsection[Set-Level Utility]{Set-Level Utility}
\label{subsec:set-rubric}
Set utility evaluates the evidence provided by the selected documents as a whole. It credits sub-criteria supported by qualifying evidence and penalizes contradictory or redundant evidence.

\paragraph{Set coverage.}
A set earns the weight of a sub-criterion once, provided at least one selected document supplies qualifying evidence. Let $\mathcal{C}$ be the candidate pool, and let $D_{i,k}=\{d\in\mathcal{C}: s_{i,k}(d)=1\}$ be the candidates that satisfy $\sigma_{i,k}$. A candidate belongs to the qualified subset $D^{+}_{i,k}\subseteq D_{i,k}$ if it passes the quality check and meets any authority or freshness requirements for that sub-criterion. An authority requirement is met when $\mathrm{tier}(d)\in\mathcal{A}_q$, where $\mathcal{A}_q=\{t:\beta_t(q)>0\}$ is the set of accepted source tiers. A freshness requirement is met when $s_{\mathrm{fresh}}(q,d)\ge\theta_{\mathrm{fresh}}$, where $\theta_{\mathrm{fresh}}$ is the threshold for qualifying evidence. For any subset $S\subseteq\mathcal{C}$, qualified coverage is
\begin{equation}
C^{+}(q,S)=\sum_{i=1}^{I}\sum_{k=1}^{K_i}\omega_{i,k}\big[D^{+}_{i,k}\cap S\neq\emptyset\big].
\label{eq:set-coverage}
\end{equation}
Because the weights sum to one, $C^{+}(q,S)\in[0,1]$. In the iPad Pro example, an official pricing page can cover the price sub-criterion, while a specialist review can cover performance and battery life without reporting the price.

\paragraph{Conflict.}
Qualified coverage gives credit for supported facts but does not penalize evidence that contradicts a corroborated value. We charge such a contradiction separately from a document's internal quality defects. Let $\mathcal{X}_{i,k}\subseteq\mathcal{C}$ be the candidates that contradict the corroborated value of sub-criterion $\sigma_{i,k}$. With a penalty of $\lambda_{\mathrm{con}}$ per contradiction, the total conflict penalty is
\begin{equation}
P_{\mathrm{con}}(S)=\lambda_{\mathrm{con}}\sum_{i=1}^{I}\sum_{k=1}^{K_i}\big|\mathcal{X}_{i,k}\cap S\big|.
\label{eq:set-conflict}
\end{equation}

\paragraph{Redundancy.}
Repeated evidence earns no additional coverage but still takes up space in the agent's context. For each sub-criterion, we charge $\lambda_{\mathrm{red}}$ for each selected document in $D_{i,k}$ beyond the first. We set $\lambda_{\mathrm{con}}>\lambda_{\mathrm{red}}$ because a contradiction can mislead the agent, whereas a duplicate consumes space without adding evidence. The total redundancy penalty is
\begin{equation}
P_{\mathrm{red}}(S)=\lambda_{\mathrm{red}}\sum_{i=1}^{I}\sum_{k=1}^{K_i}\max\big(0,\,|D_{i,k}\cap S|-1\big).
\label{eq:set-redundancy}
\end{equation}

\paragraph{Combined set utility.}
We subtract the conflict and redundancy penalties from qualified coverage and clip the result to $[0,1]$ to obtain the net utility
\begin{equation}
U_{\mathrm{net}}(q,S)=\mathrm{clip}\big(C^{+}(q,S)-P_{\mathrm{con}}(S)-P_{\mathrm{red}}(S),\,0,\,1\big).
\label{eq:set-net}
\end{equation}
The final set utility checks whether the selected evidence covers the rubric's essential criteria. It is given by
\begin{equation}
U(q,S)=\begin{cases}
\min\big(U_{\mathrm{net}}(q,S),\,\kappa\big), & \exists\,p_i\in\mathcal{E}(q)\text{ with }D^{+}_{i,k}\cap S=\emptyset\ \forall k\in\{1,\ldots,K_i\},\\[2pt]
U_{\mathrm{net}}(q,S), & \text{otherwise}
\end{cases}.
\label{eq:set-utility-full}
\end{equation}
If any essential criterion has no qualifying evidence for any of its sub-criteria, the final utility cannot exceed $\kappa$. If every essential criterion has at least one sub-criterion supported by qualifying evidence, the final utility equals $U_{\mathrm{net}}(q,S)$.

\subsubsection{Coarse-to-Fine Generation}
\label{subsec:generation-rubric}
\label{subsec:coarse-to-fine}

Both utility scores require verifiable criteria for each query. A two-stage procedure generates these criteria at search scale. The coarse stage identifies the weighted facets of the information need and specifies the query's requirements for source authority and information freshness. The fine stage translates these facets into atomic, verifiable statements, defines document- and set-level checks, and validates the resulting rubric before scoring.

\paragraph{Coarse stage.} Given $q$, three diverse LLMs (ChatGPT, Claude, and GLM) independently generate free-form answers, each grounded in live web retrieval over multiple external search engines. An extraction prompt $T_{\mathrm{gen}}$ surfaces candidate criteria $R_q^{\mathrm{cand},(\ell)}$ for each LLM $\ell\in\{1,2,3\}$, covering required information facets. Extracting criteria from answers rather than directly from $q$ leverages the natural information faceting that answer generation provides; aggregating across models captures a broader range of criteria than any single model would. A merge prompt $T_{\mathrm{merge}}$ aligns, deduplicates, and structures the three sets into a coarse skeleton $R_q^{\mathrm{coarse}}$ of high-level dimensions (e.g., ``Performance,'' ``Pricing'') that capture what matters but lack per-document specificity.

\paragraph{Fine stage.} The coarse skeleton names the dimensions an answer should cover but is too abstract to score a document. The fine stage turns it into the final rubric $R_q$ in three steps: (1) it anchors each dimension to the documents the retriever actually returns and decomposes it into atomic sub-criteria $\sigma_{i,k}$ that state what a complete answer should contain, each written as a binary condition that can be independently verified, while recording plausible but incorrect alternatives that should not count as matches; (2) it specifies what evidence each sub-criterion requires, mapping authority and freshness to the sub-criteria they apply to, adding document-level content-quality checks and set-level conflict and redundancy checks, and validating numerical and other externally verifiable claims against independent web evidence~\citep{thorne2018fever,min2023factscore,dhuliawala2024cove} so that only corroborated claims become coverage criteria; (3) it validates the rubric by merging near-duplicate criteria, rewriting or removing vague conditions, attaching a verified reference value to each retained factual criterion, and checking that the main-criterion weights sum to one and are fully allocated among their sub-criteria. Periodic human audits target recurring problems, particularly criteria too generic to distinguish among candidates.

The resulting rubric supplies the criteria for labeling individual documents and rewarding selected sets. Document labels supervise retrieval and ranking. Set rewards train an offline teacher that supplies selections for distillation.

\begingroup

\subsection[Rubric-Derived Training Supervision]{Rubric-Derived Training Supervision}
\label{subsec:labeler}

The rubric provides training supervision at the document and set levels. The Labeler predicts document utility for retrieval and ranking. A set-level evaluator scores proposed selections for training an offline teacher, whose selections are used to distill the online selector.

\subsubsection{Document-Level Label Generation}

Retrieval and ranking score documents one at a time, so they need pointwise supervision. The rubric-conditioned judge could provide it, but running the judge on every query-document pair is too expensive at corpus scale. Instead, we use the judge to label a small set of pairs offline and distill those judgments into a lightweight document-level Labeler. For a pair $(q,d)$, the judge evaluates $d$ against the atomic statements $\sigma_{i,k}$ of $R_q$ and records two kinds of output. The first is the statement-level verdict $s_{i,k}(d)\in\{0,1\}$, the binary judgment for whether $d$ satisfies $\sigma_{i,k}$. The second is a five-field vector,
\begin{equation}
y_i=\bigl(y_i^{\mathrm{util}},y_i^{\mathrm{cov}},y_i^{\mathrm{auth}},y_i^{\mathrm{fresh}},y_i^{\mathrm{qual}}\bigr)\in[0,1]^5,\qquad y_i^{\mathrm{util}}=U(q,d_i),
\label{eq:label-tuple}
\end{equation}
where $y_i^{\mathrm{cov}}=\widetilde C(q,d_i)$ is the gated statement coverage of Equation~\eqref{eq:hard-gate}, $y_i^{\mathrm{auth}}=b_{\mathrm{auth}}(q,d_i)$ is the authority bonus, $y_i^{\mathrm{fresh}}=f_{\mathrm{fresh}}(q,d_i)$ is the freshness multiplier, and $y_i^{\mathrm{qual}}$ grades content quality on a continuous scale whose zero coincides with the quality veto $v_{\mathrm{qual}}(d_i)$, as defined in Section~\ref{subsec:document-rubric}. Let $\mathcal M_{\mathrm{doc}}=\{\mathrm{util},\mathrm{cov},\mathrm{auth},\mathrm{fresh},\mathrm{qual}\}$ denote the set of five fields. Only $y_i^{\mathrm{util}}$ is the reference utility, and the other four are separate auxiliary targets rather than new terms in $U(q,d)$, so the Labeler can supervise which judgment a document fails, whether coverage, source, currency, or quality, instead of only the aggregate score.

Labeler training has two stages. SFT teaches the model to reproduce the reference judgments and provides a stable starting point. Query-grouped RL then adds the within-query comparison that the pointwise SFT loss lacks. We describe the two stages in turn.

\paragraph{Supervised Fine-Tuning.}
\label{subsubsec:labeler-sft}
\label{subsubsec:labeler-sft-objective}

SFT trains the Labeler, a document policy $\pi_{\mathrm{doc}}$, to apply the reference grading standard and emit usable structured judgments. Each training example pairs a prompt with a target trajectory. The prompt contains the instruction, the query, and one document. The target trajectory concatenates a reasoning trace and the five score fields. The reasoning trace is synthesized by a strong model from the reference annotation, so the Labeler learns to reach a score through an explicit judgment rather than to regress it directly. The statement-level verdicts stay on the annotation side, since their indices name statements the Labeler never sees. The Labeler is rubric-free at inference, and the rubric is used only to construct the training target. Inputs and targets are limited to $8{,}192$ and $2{,}048$ tokens, and examples with unparseable judgments are discarded.

The corpus is built in two steps. Queries are sampled first, then documents are sampled for each query, so that the corpus covers both routine query-document pairs and the difficult cases that distinguish documents that answer a query from those that merely share its vocabulary. We construct the corpus as follows.

\begin{itemize}
\item \textbf{Query sampling.} Domain-balanced sampling ($60\%$) draws queries at random from production search logs across time windows, clusters them semantically to remove near duplicates, and reweights them toward major domains and queries with strong freshness or authority requirements. Active learning ($20\%$) selects pairs on which the current checkpoint, trained on labels collected so far, shows repeated-rollout disagreement, high predictive entropy, or disagreement with heterogeneous models. Targeted hard-example mining ($20\%$) adds cases identified through error analysis, including missing query constraints, confused entities, negation, reversed relations, and lexical matches that do not answer the question, colloquial expressions, technical synonyms, and spelling ambiguities.
\item \textbf{Document sampling.} For each selected query, most documents come from the merged ranking output. We retain the first five candidates and then sample one candidate every ten ranks, covering both the head and deeper parts of the pool. High-quality candidates from external search are also added to broaden the evidence. Retrieval rank only determines which documents are sampled, not their labels; every document is judged against the same query-specific rubric.
\end{itemize}

Let $\mathcal D_{\mathrm{doc}}$ denote the processed corpus. For a target trajectory, $z_\nu$ is the token at position $\nu$, $z_{<\nu}$ its preceding tokens, and $\mathcal T_{\mathrm{target}}$ the positions containing reasoning and scores. We minimize
\begin{equation}
\mathcal L_{\mathrm{SFT}}
=-\mathbb E_{\mathcal D_{\mathrm{doc}}}
\left[\sum_{\nu\in\mathcal T_{\mathrm{target}}}
\log\pi_{\mathrm{doc}}
\bigl(z_\nu\mid q,d,z_{<\nu}\bigr)\right].
\label{eq:sft-loss}
\end{equation}
Reasoning and score tokens both contribute to the loss, while prompt tokens are masked. This concentrates supervision on the target trajectory rather than the prompt.

The resulting teacher can score documents independently, but SFT optimizes each target separately. It does not directly optimize the order of different documents under one query. In particular, a model can favor frequent middle utility values and compress distinctions needed for ranking. RL therefore starts from the supervised teacher and uses same-query reference labels to improve relative discrimination while retaining the meaning of the scores.

\paragraph{Query-Grouped Reinforcement Learning.}
\label{subsubsec:labeler-rl}

The SFT teacher scores documents one at a time. Query-grouped RL adds the missing within-query comparison. Rewards are computed within each query group $\mathcal V_q$, while the Labeler still sees one query-document pair per rollout. Let $\mathcal I_q$ index the real documents of query $q$, $u$ index repeated responses, and $\mathcal V_q$ collect valid document-response pairs; reference statistics use $\mathcal I_q$ before batching, so padding does not change them. The subsection has two parts. Reward Design defines the ranking, accuracy, and format rewards and combines them into an advantage. Policy Update optimizes the Labeler with a clipped GRPO objective.

\begin{figure}[!htbp]
\centering
\begin{tabular}{@{}c@{\hspace{0.02\textwidth}}c@{}}
\includegraphics[width=0.49\textwidth]{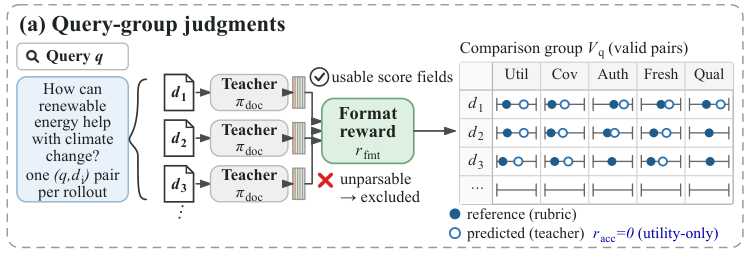} &
\includegraphics[width=0.49\textwidth]{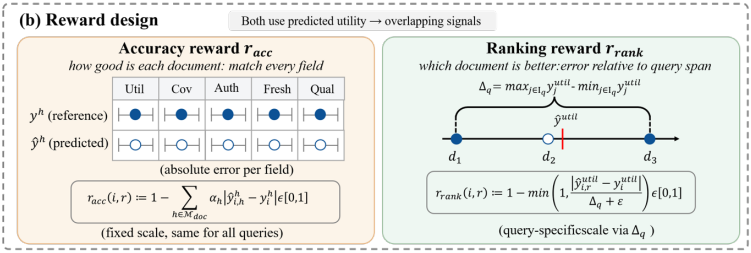}\\[2pt]
\includegraphics[width=0.49\textwidth]{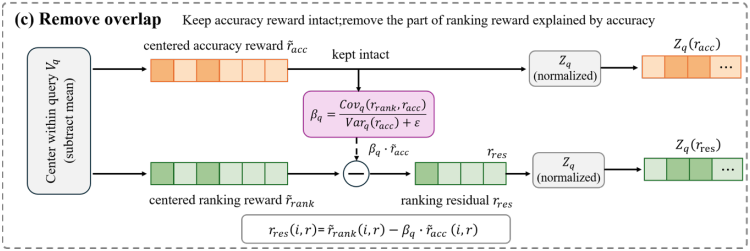} &
\includegraphics[width=0.49\textwidth]{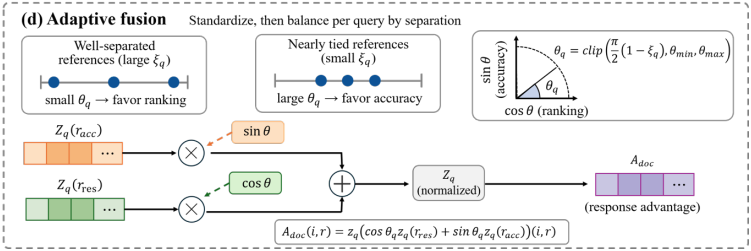}
\end{tabular}
\caption{Query-grouped RL for the pointwise teacher. \textbf{(a) Query-group judgments} The teacher scores each document of a query independently; the format reward $r_{\mathrm{fmt}}$ excludes unparseable responses, and the valid ones form the comparison group. \textbf{(b) Reward design} The ranking reward $r_{\mathrm{rank}}$ measures the utility error relative to the query's reference span; the accuracy reward $r_{\mathrm{acc}}$ is one minus the weighted mean absolute error across the five fields. The rewards can overlap because both can depend on the predicted utility. \textbf{(c) Remove overlap} After centering within the query, we subtract the estimated linear overlap from the ranking reward to obtain $r_{\mathrm{res}}$. The accuracy reward is unchanged. \textbf{(d) Adaptive fusion} The two standardized signals are combined with weights $\cos\vartheta_q$ and $\sin\vartheta_q$, favoring ranking when the reference utilities are well separated and accuracy when they are similar.}
\label{fig:labeler-rl-rewards}
\end{figure}

\subparagraph{Reward Design.}
Figure~\ref{fig:labeler-rl-rewards} summarizes the query-group reward design and adaptive fusion. The ranking reward $r_{\mathrm{rank}}$ separates documents of one query, the accuracy reward $r_{\mathrm{acc}}$ measures agreement between the five predicted scores and their reference values, and the format reward $r_{\mathrm{fmt}}$ rejects unparseable outputs. The ranking and accuracy rewards determine the advantage for valid responses.

\begin{itemize}
\item \textbf{Ranking reward.} Raw utility scores are not comparable across queries, because one query may spread its documents across the full range while another keeps them near a single value. We therefore measure the utility error relative to the span of the query's reference utilities,
\begin{equation}
\Delta_q=\max_{j\in\mathcal I_q}y_j^{\mathrm{util}}-\min_{j\in\mathcal I_q}y_j^{\mathrm{util}},
\label{eq:utility-span}
\end{equation}
and define the ranking reward as
\begin{equation}
r_{\mathrm{rank}}(i,u)=1-\min\left(1,\frac{|\hat y_{i,u}^{\mathrm{util}}-y_i^{\mathrm{util}}|}{\Delta_q+\varepsilon_{\mathrm{norm}}}\right)\in[0,1].
\label{eq:ranking-reward}
\end{equation}
Here $\varepsilon_{\mathrm{norm}}>0$ is a small constant that stabilizes the normalization. The reward is $1$ for an exact prediction and decreases linearly to $0$ once the error reaches $\Delta_q+\varepsilon_{\mathrm{norm}}$. The span comes from the reference labels, so the Labeler cannot change it through its own predictions. The same absolute error is penalized more when the query's documents are closely spaced, because it is more likely to reverse their order. This is a pointwise surrogate for ordering, not a pairwise or listwise loss, so it does not guarantee that every pair keeps its order.
\item \textbf{Accuracy reward.} For a response with all five scores valid, $\hat y_{i,u}^h\in[0,1]$ is the predicted score for field $h$, and $y_i^h$ is its reference value. The accuracy reward is one minus the weighted mean absolute error, using nonnegative field weights $\alpha_h^{\mathrm{score}}$ for $h\in\mathcal M_{\mathrm{doc}}$ that sum to one. We compute it as
\begin{equation}
r_{\mathrm{acc}}(i,u)=1-\sum_{h\in\mathcal M_{\mathrm{doc}}}\alpha_h^{\mathrm{score}}\left|\hat y_{i,u}^h-y_i^h\right|\in[0,1].
\label{eq:accuracy-reward}
\end{equation}
An exact match across all five fields gives a reward of $1$. A full-range error in one field reduces the reward by that field's weight. Unlike the ranking reward, the accuracy reward uses the same error scale across queries.
\item \textbf{Format reward.} The format reward is binary, $r_{\mathrm{fmt}}(i,u)=1$ for a response with usable fields and $0$ for an unparseable response. Fully parsed responses use both quality rewards. Utility-only responses keep the ranking reward and set $r_{\mathrm{acc}}=0$. Invalid responses are excluded from normalization and policy loss, and groups with fewer than two valid responses are dropped.
\end{itemize}

A fixed-weight baseline combines the ranking and accuracy rewards with nonnegative weights $w_{\mathrm{rank}}$ and $w_{\mathrm{acc}}$ and gives invalid responses zero reward,
\begin{equation}
r_{\mathrm{sum}}(i,u)=r_{\mathrm{fmt}}(i,u)\left[w_{\mathrm{rank}}r_{\mathrm{rank}}(i,u)+w_{\mathrm{acc}}r_{\mathrm{acc}}(i,u)\right].
\label{eq:weighted-reward}
\end{equation}
When the accuracy reward includes the utility field, correcting that prediction can improve both rewards. We center both rewards over the valid responses in $\mathcal V_q$ and subtract the estimated linear overlap from the ranking reward,
\begin{equation}
\beta_{\mathrm{res}}(q)=\frac{\operatorname{Cov}_{\mathcal V_q}(r_{\mathrm{rank}},r_{\mathrm{acc}})}{\operatorname{Var}_{\mathcal V_q}(r_{\mathrm{acc}})+\varepsilon_{\mathrm{proj}}},
\qquad
r_{\mathrm{res}}(i,u)=\tilde r_{\mathrm{rank}}(i,u)-\beta_{\mathrm{res}}(q)\tilde r_{\mathrm{acc}}(i,u),
\label{eq:residualization}
\end{equation}
where $\tilde r$ is centered over $\mathcal V_q$ and $\varepsilon_{\mathrm{proj}}>0$ is a numerical stabilizer. The accuracy reward is unchanged. If its group variance is negligible, we use the centered ranking reward $\tilde r_{\mathrm{rank}}$ as the residual.

The ranking residual and the accuracy reward can still vary on different scales, so we standardize each over the valid responses in $\mathcal V_q$. The operator $z_q$ subtracts the group mean and divides by the group standard deviation plus a positive stabilizer. The relative weights depend instead on the reference utilities of the real documents in $\mathcal I_q$ before batching. The RL corpus retains only queries with at least two distinct reference utilities. Let $s_q$ be the standard deviation of those utilities and $N_q^{\mathrm{uniq}}$ the number of distinct values after rounding to precision $\delta$. The separation score $\zeta_q$ combines the standard deviation rescaled using fixed bounds $s_{\min}<s_{\max}$ and the normalized count, with mixing weight $w\in[0,1]$. It sets the angle $\vartheta_q$ used to weight the standardized signals,
\begin{equation}
\begin{aligned}
\zeta_q
&=w\,\operatorname{clip}\!\left(\frac{s_q-s_{\min}}{s_{\max}-s_{\min}},\,0,\,1\right)+(1-w)\frac{N_q^{\mathrm{uniq}}-1}{|\mathcal I_q|-1},\\
\vartheta_q&=\operatorname{clip}\left(\frac{\pi}{2}(1-\zeta_q),\,\vartheta_{\min},\,\vartheta_{\max}\right),\\
A_{\mathrm{doc}}&=z_q\left(\cos\vartheta_q\,z_q(r_{\mathrm{res}})+\sin\vartheta_q\,z_q(r_{\mathrm{acc}})\right).
\end{aligned}
\label{eq:final-advantage}
\end{equation}
A higher $\zeta_q$ gives more weight to the ranking residual and less to the accuracy reward when the angle is not clipped. The bounds $0\le\vartheta_{\min}<\vartheta_{\max}<\pi/2$ keep the ranking weight positive. The outer $z_q$ rescales the combined signal before its entries $A_{\mathrm{doc}}(i,u)$ enter the policy update.

\subparagraph{Policy Update.}
Each valid response shares one advantage across its reasoning and score tokens. Prompt tokens do not enter this update. We optimize the Labeler with a clipped GRPO objective that uses group-relative advantages,
\begin{equation}
\begin{aligned}
\mathcal J(\theta)&=\mathbb E_q\left[\frac{1}{|\mathcal V_q|}\sum_{(i,u)\in\mathcal V_q}\frac{1}{|o_{i,u}|}\sum_{\nu=1}^{|o_{i,u}|}\right.\\
&\quad\left.\min\left(\rho_{i,u,\nu}(\theta)A_{\mathrm{doc}}(i,u),\,\operatorname{clip}(\rho_{i,u,\nu}(\theta),1-\varepsilon_{\mathrm{clip}},1+\varepsilon_{\mathrm{clip}})A_{\mathrm{doc}}(i,u)\right)\right],
\end{aligned}
\label{eq:grpo}
\end{equation}
where $o_{i,u}$ is the token sequence of response $(i,u)$, $\rho_{i,u,\nu}(\theta)$ is the ratio of the current policy to the previous policy on token $\nu$, and $\varepsilon_{\mathrm{clip}}$ is the clipping range. A frozen-reference KL penalty and entropy regularization stabilize training. A low-weight ListNet-style auxiliary loss aligns same-query scoring-token likelihoods with the reference score distribution. It enters the training objective separately from the rewards and does not change the serving input. We compute reference statistics before capping or padding the query groups. Padded documents do not contribute to rewards or policy loss.

\subsubsection[Set-Level Label Generation]{Set-Level Label Generation}
\label{subsec:set-level-teacher}

We train an offline model to select document sets from ranked candidates. Its selections serve as targets for the online Gist Selector, so we call it the set-level teacher. We use Qwen3-14B as its backbone. After supervised fine-tuning, we refine the teacher with adaptive tutoring optimization (ATO). A fixed model scores its sampled sets against the query rubric. We call this model the Rubric-Conditioned Evaluator.

\paragraph{Cold Start.}
Given a query $q$, its ranked candidate pool $\mathcal C_q$, and the rubric $R_q$, \texttt{DeepSeek-V4-Pro} selects a set and returns its document identifiers as a sequence $y^\star$. We use this sequence as the target for supervised fine-tuning (SFT). The rubric is used to generate $y^\star$ but the teacher sees only $(q,\mathcal C_q)$ during SFT. The same SFT checkpoint initializes the trainable policy $\pi_\theta$ and the frozen tutoring policy $\pi_\xi$. Figure~\ref{fig:ato-overview} shows both stages.

\begin{figure}[!htbp]
\centering
\includegraphics[width=\textwidth]{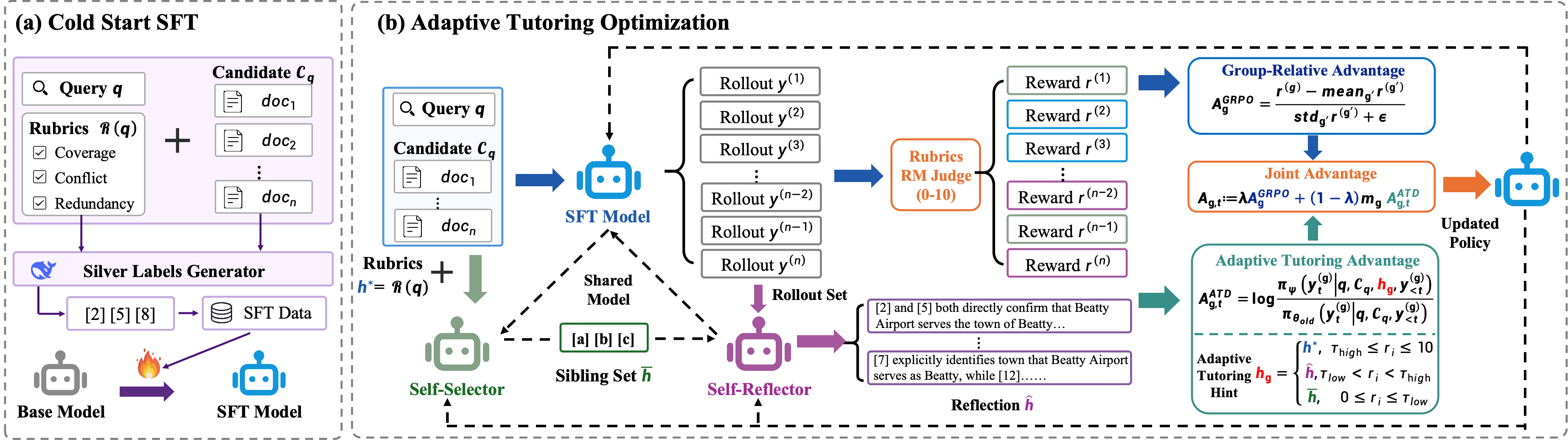}
\caption{Training the set-level teacher. \textbf{(a) Cold start.} DeepSeek-V4-Pro uses the rubric to generate the document IDs used as SFT targets. \textbf{(b) Adaptive tutoring optimization.} The evaluator scores the teacher's sampled sets. A frozen tutoring policy uses training-only hints to re-score the sampled tokens, and the two advantages jointly update the teacher. Equation~\eqref{eq:set-teacher-hint} gives the full hint rule, including the fallback to the rubric.}
\label{fig:ato-overview}
\end{figure}

\paragraph{Set-Level Reward.}
\label{subsec:set-level-reward-construction}
\label{subsec:pe-judge}
For each query, a snapshot $\pi_{\theta_{\mathrm{old}}}$ of the trainable policy samples $G$ document identifier sequences $y^{(g)}$ from $(q,\mathcal C_q)$. A valid sequence denotes a set $S^{(g)}$. The Rubric-Conditioned Evaluator, built on \texttt{DeepSeek-V4-Flash}, scores each set against $R_q$. This score supplies the reward $r^{(g)}=\hat U_\phi(q,S^{(g)})$. The tutoring thresholds are defined on the evaluator's reward scale, distinct from the normalized utility $U(q,S)$ in Section~\ref{subsec:set-rubric}. Malformed outputs receive a low format reward for group comparison and do not receive token-level feedback. With $\varepsilon>0$ for numerical stability, the group-relative advantage is
\begin{equation}
A_g^{\mathrm{GRPO}}=\frac{r^{(g)}-\operatorname{mean}_{g'}r^{(g')}}{\operatorname{std}_{g'}r^{(g')}+\varepsilon}.
\label{eq:set-teacher-grpo-advantage}
\end{equation}
This advantage compares sets, but every token in a rollout receives the same value. It cannot distinguish a useful choice from a redundant one within the same set.

\paragraph{Adaptive Tutoring Optimization.}
\label{subsec:token-level-reward}
The tutoring procedure gives feedback on individual selection tokens. The sampling snapshot proposes an alternative set $\bar S$ using the rubric and can compare it with the sampled selection to identify useful documents the rollout omits or selected documents that introduce redundancy or conflict. Let $h^*=R_q$ be the rubric hint, $\bar h$ the alternative set as a hint, and $\hat h_g$ the resulting critique. For a valid rollout, thresholds $\tau_{\mathrm{low}}<\tau_{\mathrm{high}}$ on the evaluator's reward scale determine the hint,
\begin{equation}
h_g=\begin{cases}
\hat h_g,& \tau_{\mathrm{low}}<r^{(g)}<\tau_{\mathrm{high}}\text{ and }\hat U_\phi(q,\bar S)>r^{(g)},\\[2pt]
\bar h,& r^{(g)}\le\tau_{\mathrm{low}}\text{ and }\hat U_\phi(q,\bar S)>r^{(g)},\\[2pt]
h^*,& \text{otherwise}.
\end{cases}
\label{eq:set-teacher-hint}
\end{equation}
High-scoring rollouts use the rubric alone. With the same evaluator scoring both sets, the two other hints are used only if the alternative scores strictly higher than the sampled set. Otherwise, the tutor receives only the rubric.

For a valid rollout, the frozen tutor scores each sampled token $y_t^{(g)}$ given the hint $h_g$, and the sampling snapshot scores the same token without the hint. Both condition on the same sampled prefix $y_{<t}^{(g)}$ without generating a new sequence. The difference in log probabilities gives the token-level advantage
\begin{equation}
\begin{aligned}
A^{\mathrm{tut}}_{g,t}
&=\log\pi_\xi(y_t^{(g)}\mid q,\mathcal C_q,h_g,y_{<t}^{(g)})\\
&\quad-\log\pi_{\theta_{\mathrm{old}}}(y_t^{(g)}\mid q,\mathcal C_q,y_{<t}^{(g)}).
\end{aligned}
\label{eq:set-teacher-token-advantage}
\end{equation}
Malformed outputs retain the group-relative advantage but skip tutoring. Let $m_g=1$ for a valid rollout and $0$ otherwise. The combined advantage with mixing weight $\lambda\in[0,1]$ is
\begin{equation}
A_{g,t}=\lambda A_g^{\mathrm{GRPO}}+(1-\lambda)m_g A^{\mathrm{tut}}_{g,t},
\label{eq:set-teacher-joint-advantage}
\end{equation}
Let $\rho_{g,t}$ denote the ratio of the trainable policy's token probability to the snapshot's probability, both conditioned on $(q,\mathcal C_q,y_{<t}^{(g)})$ without a hint. With clipping parameter $\varepsilon_{\mathrm{clip}}$, we update the teacher by minimizing
\begin{equation}
\mathcal L_{\mathrm{ATO}}=-\mathbb E_{g,t}\!\left[\min\!\left(\rho_{g,t}A_{g,t},\operatorname{clip}(\rho_{g,t},1-\varepsilon_{\mathrm{clip}},1+\varepsilon_{\mathrm{clip}})A_{g,t}\right)\right].
\label{eq:set-teacher-ato-loss}
\end{equation}
The trained teacher generates selections offline for distilling the online selector in Section~\ref{sec:selection}.

\endgroup

\section{Utility-Aligned Search Pipelines}
\label{sec:models-serving}

The retriever and ranker learn from document utility predicted by the Labeler in Section~\ref{sec:label-generation}. The retriever gathers a candidate pool, and the FineGist ranker scores its documents using compressed representations. The Gist Selector learns from the offline teacher and selects the evidence set passed to the agent.

\subsection{The Retriever}
\label{sec:retrieval}

Retrieval is the first learned stage of the online cascade. The system combines lexical matching~\citep{robertson2009probabilistic}, dense retrieval~\citep{karpukhin2020dpr,reimers2019sbert}, and query rewriting~\citep{gao2023hyde,ma2023rewrite} to build a broad candidate pool, and the trainable component is a shared dense encoder that produces the dense candidates and re-scores the merged pool.

\subsubsection{Single- and Multi-Vector Retrieval}
\label{subsubsec:dense-retrieval-model}

The dense model is a shared-parameter dual encoder~\citep{karpukhin2020dpr} built on Qwen3-Embedding. The same backbone encodes queries and documents independently, with no cross-sequence attention, under a fully bidirectional attention mask~\citep{devlin2019bert}, so document representations are computed offline. A single forward pass yields the hidden states from which both representations are read. Single-vector retrieval uses one vector per document, so it can index the full corpus and recall candidates with approximate nearest neighbor. Multi-vector retrieval compares several vectors per document and gives finer matching, but the storage and matching cost rules out full-corpus scanning, so it scores only the merged candidate pool.

\paragraph{Input Construction.}
Let $\iota_q$ and $\iota_d$ denote the query- and document-side instruction prefixes, and let the tokenized query and document contents be $\{x_1^q,\ldots,x_{L_q}^q\}$ and $\{x_1^d,\ldots,x_{L_d}^d\}$. Each input concatenates its instruction, text, and the EOS token, followed by trainable aggregation tokens:
\begin{align}
\mathbf{X}_q &= [\iota_q,x_1^q,\ldots,x_{L_q}^q,\mathrm{EOS},\mathrm{token}^{q}_{0},\ldots,\mathrm{token}^{q}_{n_q-1}],\\
\mathbf{X}_d &= [\iota_d,x_1^d,\ldots,x_{L_d}^d,\mathrm{EOS},\mathrm{token}^{d}_{0},\ldots,\mathrm{token}^{d}_{n_d-1}].
\label{eq:retrieval-inputs}
\end{align}
We use $n_q=8$ query aggregation tokens, written $[Q_0],\ldots,[Q_{n_q-1}]$, and $n_d=32$ document aggregation tokens, written $[D_0],\ldots,[D_{n_d-1}]$. They are distinct vocabulary entries trained jointly with the encoder, marking the input role and providing separate slots for query needs and document evidence. The final-layer hidden states are
\begin{equation}
\mathbf{H}_q=\operatorname{Enc}_{\theta}(\mathbf{X}_q),\qquad
\mathbf{H}_d=\operatorname{Enc}_{\theta}(\mathbf{X}_d).
\label{eq:retrieval-hidden-states}
\end{equation}
Because attention is bidirectional, each token reads the whole input, so its hidden state summarizes the query or document. These hidden states become the multi-vectors.

\paragraph{Single-Vector Retrieval.}
The single-vector branch reads and normalizes the final-layer EOS states:
\begin{equation}
\mathbf{h}_q=\operatorname{norm}\!\left(\mathbf{H}_q[\mathrm{EOS}]\right),\qquad
\mathbf{h}_d=\operatorname{norm}\!\left(\mathbf{H}_d[\mathrm{EOS}]\right),
\label{eq:single-vector-representation}
\end{equation}
where $\operatorname{norm}(\cdot)$ denotes L2 normalization. Their cosine similarity is
\begin{equation}
s_{\mathrm{sv}}(q,d)=\cos(\mathbf{h}_q,\mathbf{h}_d).
\label{eq:single-vector-score}
\end{equation}
Document vectors $\mathbf{h}_d$ are precomputed in an approximate nearest-neighbor (ANN) index~\citep{johnson2019billion}, and each original or rewritten query is encoded and searched against it for dense candidate generation. To support multiple deployment dimensions, we train the single-vector branch with Matryoshka representation learning: the contrastive objectives are applied to the full 1024-dimensional EOS embedding and to its first 128, 256, and 512 dimensions. A single trained encoder can therefore be deployed at multiple embedding sizes without retraining, which lets the serving system trade index size and search latency against recall.

\paragraph{Multi-Vector Retrieval.}
The multi-vector branch runs only over the finite candidate pool formed by merging and deduplicating the lexical, single-vector dense, and query-rewrite results. Each aggregation token has an independent fully connected projection into a common $D_{\mathrm{mv}}=64$ space:
\begin{align}
\mathbf{q}_i &= \operatorname{norm}\!\left(\mathrm{FC}^{q}_{i}\bigl(\mathbf{H}_q[\mathrm{token}^{q}_{i}]\bigr)\right),
&& i=0,\ldots,n_q-1,\\
\mathbf{d}_j &= \operatorname{norm}\!\left(\mathrm{FC}^{d}_{j}\bigl(\mathbf{H}_d[\mathrm{token}^{d}_{j}]\bigr)\right),
&& j=0,\ldots,n_d-1.
\label{eq:multi-vector-projection}
\end{align}
The query and document matrices are therefore $\mathbf{Q}\in\mathbb{R}^{n_q\times D_{\mathrm{mv}}}$ and $\mathbf{D}\in\mathbb{R}^{n_d\times D_{\mathrm{mv}}}$. For a query--document pair, each query vector finds the document vector with the highest cosine similarity, and these maxima are averaged to obtain the mean MaxSim score:
\begin{equation}
s_{\mathrm{mv}}(q,d)
=\frac{1}{n_q}\sum_{i=0}^{n_q-1}\max_{0\le j<n_d}\cos(\mathbf{q}_i,\mathbf{d}_j).
\label{eq:multi-vector-score}
\end{equation}
Because corpus-wide multi-vector search would incur substantially greater storage and matching cost, document multi-vectors are stored offline and the original query scores only the merged pool, producing the unified top-$N$ list $\mathcal{C}_{R}(q)$.

\subsubsection[Utility-Aligned Fine-Tuning]{Utility-Aligned Fine-Tuning}
\label{subsec:retrieval-training}
\label{subsubsec:retrieval-finetuning}
We fine-tune both retrieval branches on document utility scores from a frozen Labeler.

\paragraph{Candidate Construction and Labeling.}
We merge and deduplicate lexical, single-vector dense, and query-rewrite results into a candidate group $\mathcal C_q$ for each query. For hard negatives, we look for high-ranked or semantically similar documents that offer little useful evidence. We also include documents that answer a perturbed query but miss the original need, and near neighbors from different retrieval routes to reflect the mix seen at serving time. The frozen Labeler scores each candidate against the original query, giving $\hat U_\psi(q,d)$. Scores at or above $u_+$ define the positive pool, and scores at or below $u_-$ define the within-query negative pool.

\paragraph{Retrieval Losses.}
Utility-weighted InfoNCE separates positives from negatives. Each instance $i$ in batch $\mathcal B_{\mathrm{doc}}$ pairs query $q_i$ with one positive $d_i^+$ and a negative set $\mathcal N_i$ that includes sampled within-query negatives and documents from other queries in the batch. Let $a_{id}=\exp(s_r(q_i,d)/\tau)$, where $s_r$ is the similarity for branch $r$ and $\tau>0$ is the temperature. The loss is
{
\begin{equation}
\mathcal L_{\mathrm{NCE}}^r
=-\frac{1}{|\mathcal B_{\mathrm{doc}}|}
\sum_{i\in\mathcal B_{\mathrm{doc}}}
\log\frac{p_i^+}{p_i^+ + \sum_{d\in\mathcal N_i}w_{id}a_{id}},
\qquad p_i^+=\hat U_\psi(q_i,d_i^+)a_{i d_i^+}.
\label{eq:retrieval-nce-loss}
\end{equation}
}
Here $w_{id}$ is the negative weight, given by $1-\hat U_\psi(q_i,d)$ for negatives scored by the Labeler against $q_i$.

Within the positive pool, $\mathcal L_{\mathrm{pair}}^r$ compares documents for the same query whose Labeler utilities differ by more than $\delta=0.1$. It penalizes the pair when the higher-utility document's similarity does not exceed the other's by a margin. To supervise the entire candidate group $\mathcal C_q$, including documents between the two thresholds, we apply a common softmax temperature to Labeler utilities and retriever similarities. The distillation loss $\mathcal L_{\mathrm{KL}}^r$ minimizes KL divergence from the resulting Labeler distribution to the retriever distribution. For branch $r$, the combined loss is
\begin{equation}
\mathcal{L}^{r}_{\mathrm{align}}
=0.1\,\mathcal{L}^{r}_{\mathrm{NCE}}
+\mathcal{L}^{r}_{\mathrm{pair}}
+\mathcal{L}^{r}_{\mathrm{KL}}.
\label{eq:retrieval-align-loss}
\end{equation}
The single-vector and multi-vector branches each compute this combination, and the two branch losses are summed with equal weight. They share one encoder forward pass, so their gradients update the shared backbone.

\subsection{The Ranker}
\label{sec:ranking}

\begingroup

The ranker re-scores the candidates returned by retrieval and passes the best ones to selection. This section presents FineGist, the model that performs this stage. We describe its document memory, which lets the ranker read compact offline representations instead of full documents, and the objectives used to train the compressor and the ranker.\par
\endgroup

\subsubsection{FineGist: Gist-Based Ranking Memory}
\label{subsec:finegist}
\label{subsec:ranking-model}
\begingroup

This subsection describes the memory architecture of the ranker. It covers segment-level Gist compression and hierarchical KV reuse, which stores the cache compactly across layers.

\begin{figure}[htbp]
\centering
\includegraphics[width=\textwidth]{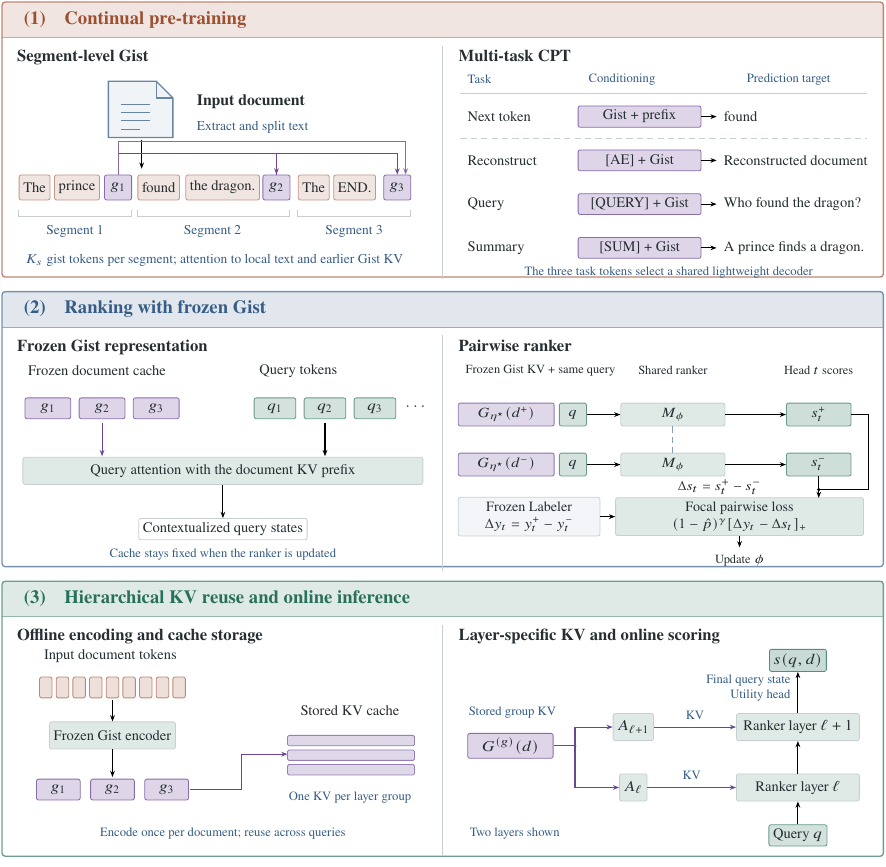}
\caption{Overview of FineGist, consisting of three stages: (1) multi-task continual pre-training for segment-level Gist encoding; (2) pairwise ranking fine-tuning with frozen Gist representations; (3) online inference empowered by hierarchical KV reuse. Documents are split into segments and compressed into compact KV representations offline. At serving time, the ranker scores query-document pairs using precomputed Gist cache, and hierarchical KV reuse lowers per-document storage cost.}
\label{fig:finegist-flow}
\end{figure}

\paragraph{Segment-Level Gist.}

FineGist stores each document as a compact set of key-value states instead of re-reading the full text for every query. A transformer encodes a document into keys and values at every layer, and these states form the KV cache that lets the model attend to the document. The cache grows with document length and layer count, so full-document ranking is expensive. Gist compression replaces the full cache with $K_{\mathrm{G}}$ learnable gist tokens that read the document, and keeps only their states,
\begin{equation}
G_{\eta}(d)
=\left\{\left(\widetilde{K}_{\eta,\ell}(d),\widetilde{V}_{\eta,\ell}(d)\right)\right\}_{\ell=1}^{L},
\qquad
\widetilde{K}_{\eta,\ell},\widetilde{V}_{\eta,\ell}
\in\mathbb{R}^{K_{\mathrm{G}}\times d_{\mathrm{model}}},
\label{eq:gist-kv}
\end{equation}
where $\eta$ denotes the compressor parameters, $L$ is the number of transformer layers, and $d_{\mathrm{model}}$ is the hidden dimension. The resulting cache is computed once per document and reused for every query.

A single set of $K_{\mathrm{G}}$ gist tokens attending to the entire document blends information from structurally distinct sections into one entangled representation. A user searching for battery life needs to know the term appears in the specifications section, not in the reviews, but a flat encoder cannot preserve positional locality. We partition the document into $N_{\mathrm{seg}}$ consecutive equal-length segments $\{d^{(1)}, \dots, d^{(N_{\mathrm{seg}})}\}$ and allocate $K_{\mathrm{s}} = K_{\mathrm{G}}/N_{\mathrm{seg}}$ gist tokens to each. Segments are processed in order. The gist tokens of segment $j$ compute attention over two sets of keys and values, those of the local text $d^{(j)}$ and those stored from the gist tokens of preceding segments, $G_{\eta}(d^{(1:j-1)})$. This cross-segment attention chains the segment caches, so each segment is compressed with access to the compressed history before it. The new gist states are stored and passed to the next segment. This preserves locality. Each segment encodes a specific region, so queries can match the relevant portion without interference.

\paragraph{Hierarchical KV Reuse.}

After Gist compression, per-document storage remains $\Theta(K_{\mathrm{G}}Ld_{\mathrm{model}})$: the token dimension has been reduced $10$--$30\times$, but every layer stores an independent KV copy. This is wasteful because adjacent layers produce highly similar KV representations.

\subparagraph{Layer grouping.}
We partition the $L$ layers into $G_{\mathrm{KV}}$ groups ($G_{\mathrm{KV}}\ll L$), each containing $L/G_{\mathrm{KV}}$ adjacent layers that share one gist KV representation $G^{(g)}(d)$ for group $g\in[G_{\mathrm{KV}}]$, reducing storage by $L/G_{\mathrm{KV}}$:
\begin{equation}
\text{Per-doc storage}\ \propto\ K_{\mathrm{G}}\cdot G_{\mathrm{KV}}\cdot d_{\mathrm{model}}.
\label{eq:hierarchical-storage}
\end{equation}

Naively broadcasting the same KV across layers, however, collapses the hierarchical abstraction transformers depend on: lower layers encode syntax, upper layers encode semantics.

\subparagraph{Layer-specific adapters.}
To recover layer-specific expressiveness, each layer $\ell$ in group $g$ applies a lightweight MLP adapter $A_{\ell}$ with bottleneck dimension $d_{\mathrm{bn}}\ll d_{\mathrm{model}}$:
\begin{equation}
\widetilde{G}_{\ell}(d)=A_{\ell}\!\left(G^{(g)}(d)\right),
\qquad \ell\in\operatorname{group}(g).
\label{eq:layer-adapter}
\end{equation}
When hierarchical KV reuse is used, adapters are trained jointly with the gist encoder under multi-task CPT and shared across all documents, so total storage becomes $N\cdot K_{\mathrm{G}}\cdot G_{\mathrm{KV}}\cdot d_{\mathrm{model}}+L\cdot|A_{\ell}|$, where $|A_{\ell}|$ denotes the parameter count of a single adapter and the second term vanishes relative to the first at production scale ($N\sim10^{8}$--$10^{9}$). The grouping granularity $G_{\mathrm{KV}}$ and bottleneck dimension $d_{\mathrm{bn}}$ jointly control the storage--fidelity trade-off: $G_{\mathrm{KV}}=L$ recovers per-layer storage, $G_{\mathrm{KV}}=1$ minimizes storage. We use $d_{\mathrm{bn}}=64$, adding negligible inference cost on the ranker's critical path.

\par
\endgroup

\subsubsection{FineGist Pre-Training and Ranking}
\label{subsec:pretraining}
\label{subsec:finegist-training}
\begingroup

This section describes the training procedure of FineGist, including multi-task continual pre-training, which preserves retrieval-critical signals under compression, and ranking fine-tuning, which trains the ranker on the frozen Gist cache.

\paragraph{Multi-Task Continual Pre-Training.}

Segment-level encoding preserves structure, but the training objective determines what information survives compression. Standard next-token prediction maximizes likelihood of frequent patterns; rare product codes, entity names, and numerical specifications contribute negligibly. Under high compression, the first signals lost are those deviating from the statistical prior.

To counteract this, starting from a pre-trained $L$-layer transformer with $K_{\mathrm{G}}$ inserted gist tokens, we train with four objectives. The reconstruction, query generation, and summary generation objectives share a lightweight decoder and differ only in the task token: \texttt{[AE]} for reconstruction, \texttt{[QUERY]} for query generation, \texttt{[SUM]} for summary generation.

Next-token prediction anchors the gist representation in pre-trained linguistic knowledge, where $x_t$ denotes the $t$-th token of the document:
\begin{equation}
\mathcal{L}_{\mathrm{LM}}
=-\sum_{t=1}^{T}\log p_{\eta}\!\left(x_t \mid g_1,\dots,g_{K_{\mathrm{G}}},x_{<t}\right).
\label{eq:cpt-lm}
\end{equation}

Autoencoding reconstruction is the only objective that directly counteracts this failure mode. LM loss ignores rare tokens; dropping a product code barely affects the objective. A lightweight decoder reconstructs the document from $G_{\eta}(d)$, penalizing any entity, number, or technical term that cannot be recovered:
\begin{equation}
\mathcal{L}_{\mathrm{recon}}
=-\frac{1}{|d|}\sum_{t=1}^{|d|}\log p_{\eta}\!\left(d_t \mid G_{\eta}(d),[\mathrm{AE}],d_{<t}\right).
\label{eq:cpt-recon}
\end{equation}

Query generation forces the representation to surface the attributes that drive retrieval. Click logs reveal which document attributes users actually search for (e.g., brand and model, not full specifications):
\begin{equation}
\mathcal{L}_{\mathrm{qgen}}
=-\frac{1}{|q|}\sum_{t=1}^{|q|}\log p_{\eta}\!\left(q_t \mid G_{\eta}(d),[\mathrm{QUERY}],q_{<t}\right).
\label{eq:cpt-qgen}
\end{equation}

Summary generation encodes the document's topic structure at coarser granularity, where $s_t$ denotes the $t$-th token of the document's summary:
\begin{equation}
\mathcal{L}_{\mathrm{summ}}
=-\frac{1}{|s|}\sum_{t=1}^{|s|}\log p_{\eta}\!\left(s_t \mid G_{\eta}(d),[\mathrm{SUM}],s_{<t}\right).
\label{eq:cpt-summ}
\end{equation}

The full CPT loss combines all four objectives with task-specific weights $\lambda_{\mathrm{recon}}$, $\lambda_{\mathrm{qgen}}$, and $\lambda_{\mathrm{summ}}$:
\begin{equation}
\mathcal{L}_{\mathrm{CPT}}
=\mathcal{L}_{\mathrm{LM}}
+\lambda_{\mathrm{recon}}\mathcal{L}_{\mathrm{recon}}
+\lambda_{\mathrm{qgen}}\mathcal{L}_{\mathrm{qgen}}
+\lambda_{\mathrm{summ}}\mathcal{L}_{\mathrm{summ}}.
\label{eq:finegist-cpt}
\end{equation}
The four objectives are balanced by corpus-level data mixing rather than by additional per-loss weights. Training batches are sampled for LM continuation, reconstruction, query generation, and summarization at ratios of $35\%$, $35\%$, $20\%$, and $10\%$, respectively, with equal loss weight within each batch, so the $\lambda$ coefficients in Equation~\eqref{eq:finegist-cpt} are all $1.0$. The reconstruction decoder is discarded after CPT, and the encoder then serves as a ranker-agnostic document compressor.

\paragraph{Ranking Fine-Tuning.}

In the original Gist formulation, the same parameters compress the document and score it. For search, every ranker update would then invalidate all cached representations and force full-corpus re-encoding. We avoid this by freezing the Gist encoder after pre-training. Its parameters $\eta^{\star}$ are never updated, and a separately parameterized ranker $M_{\phi}$ reads the frozen representations:
\begin{equation}
s(q,d)=\mathbf{w}_{\phi}^{\top}\cdot M_{\phi}\!\left([G_{\eta^{\star}}(d);q]\right)[-1],
\label{eq:gist-ranker-score}
\end{equation}
where $[G_{\eta^{\star}}(d);q]$ concatenates the frozen Gist KV prefix with the query.

The ranker is a Qwen3-4B decoder with five scoring heads that share the encoder: utility, coverage, authority, freshness, and quality. The utility head is supervised by the frozen Labeler's utility prediction $\hat U_\psi(q,d)$; the four auxiliary heads are supervised by the Labeler's corresponding fields. Only the utility head is used at inference; the auxiliary heads act as multi-task regularizers that shape the shared representation.

For each query, we form pairs $(d^{+},d^{-})$ when the Labeler assigns strictly higher utility to one document. For each head $t$, we minimize the focal pairwise loss
\begin{equation}
\mathcal{L}_{t}=\frac{1}{|\mathcal{P}|}\sum_{(i,j)\in\mathcal{P}}(1-\hat p_{ij})^{\gamma}\operatorname{ReLU}\!\left(\Delta y_{ij}^{t}-\Delta s_{ij}^{t}\right),
\label{eq:focal-pairwise}
\end{equation}
where $\hat p_{ij}=\sigma(s_i-s_j)$, $\Delta y_{ij}^{t}$ is the label gap for head $t$, $\Delta s_{ij}^{t}$ is the predicted score gap, and $\gamma=2.0$. The utility head carries weight $1.0$ and the four auxiliary heads are down-weighted by $\lambda_{\mathrm{aux}}=0.5$:
\begin{equation}
\mathcal{L}_{\mathrm{rank}}=\mathcal{L}_{\mathrm{util}}+\lambda_{\mathrm{aux}}\sum_{t\in\{\mathrm{cov},\mathrm{auth},\mathrm{fresh},\mathrm{qual}\}}\mathcal{L}_{t}.
\label{eq:rank-multi-task}
\end{equation}
During fine-tuning, $G_{\eta^{\star}}(d)$ is randomly replaced with a textual summary for $20\%$ of samples, so the ranker handles cache misses without scoring divergence. The frozen encoder therefore removes re-encoding from ranker updates, lets the same cache serve multiple rankers, and makes offline encoding independent of online query volume.

\par
\endgroup

\subsection{The Selector}
\label{sec:selection}

The online selector uses the set-level teacher from Section~\ref{subsec:set-level-teacher} as its source of supervision. At serving time, it compresses the top 50 documents from the ranker and selects an evidence set from their compact representations. We call this model the Gist Selector.

\subsubsection{Compressed Set Selection}
\label{subsec:selection-architecture}

The Gist Selector separates per-document compression from joint selection. A Gist encoder turns each document into a compact set of gist states, and the Joint Selector selects the output set from those states.

\begin{figure}[!ht]
\centering
\includegraphics[width=\textwidth]{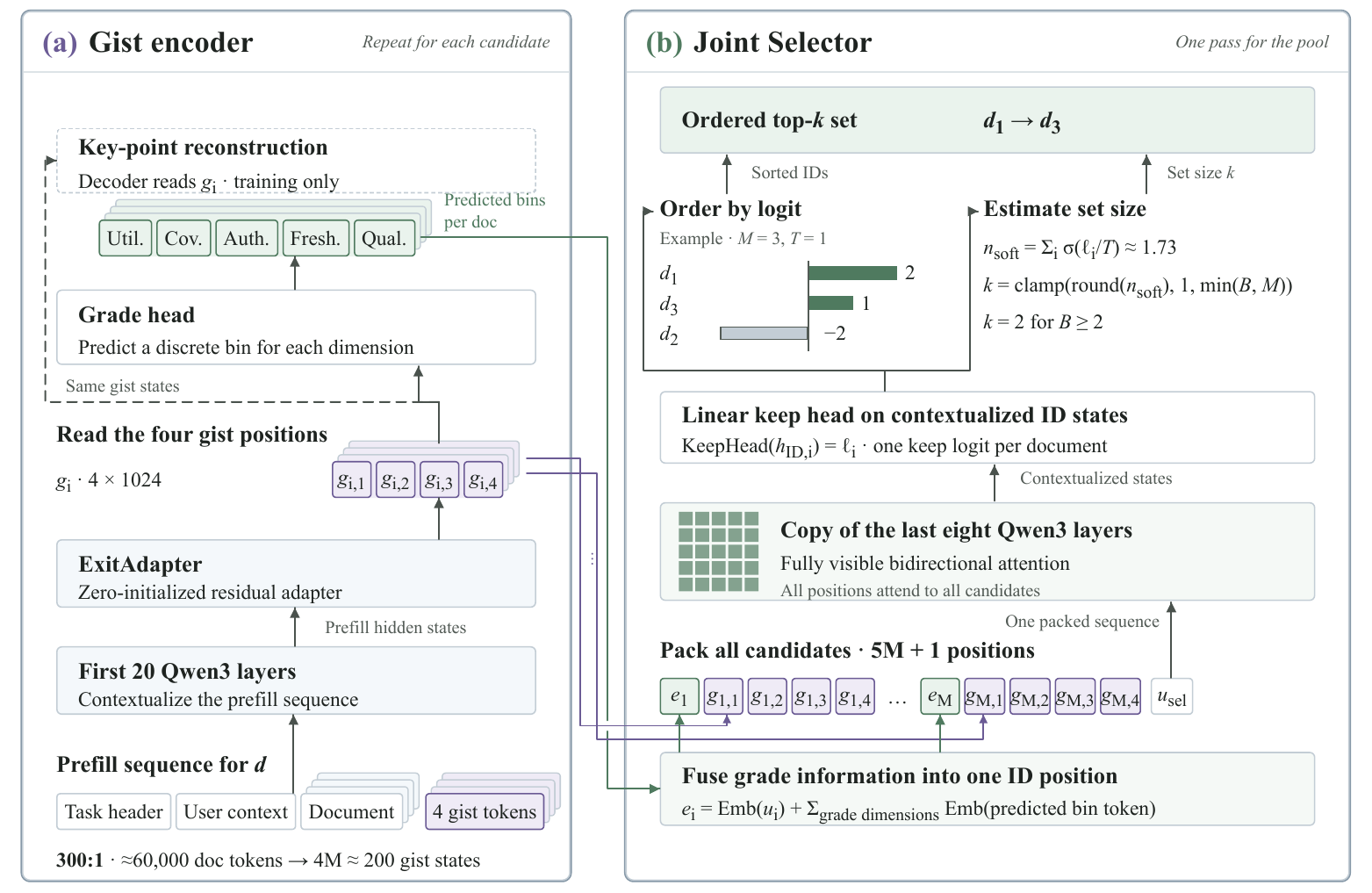}
\caption{The Gist Selector. \textbf{(a) Gist encoder.} Each candidate is encoded independently with the query carried in the uncompressed user-context prefix. The encoder retains four 1024-dimensional gist states per document, compressing roughly $6\times10^4$ document tokens into $4M\approx200$ positions ($300{:}1$). A training-only decoder reconstructs key points, and a grade head predicts one bin for each of five grade dimensions. \textbf{(b) Joint Selector.} Each candidate contributes one identifier position, which sums the ID embedding and the five predicted grade embeddings, followed by its four gist states. Full bidirectional attention lets every position attend to the entire sequence. The keep head reads the contextualized identifier positions. The same keep logits determine both the set size $k$ and the resulting document order.}
\label{fig:gistrank}
\end{figure}

\paragraph{Gist encoder.}
\label{subsec:gist-encoder}
The Joint Selector must compare all candidates in one pass, but reading every full document is too expensive. The Gist encoder therefore compresses each document independently into a small set of gist states that the joint stage can read. It appends a few learnable gist tokens to the document prefill, following Gist-token compression~\citep{mu2023gisttokens,chevalier2023autocompressors}; after the encoder, their hidden states summarize the document and form its compressed representation $g_i$. The encoder ends with a zero-initialized ExitAdapter, a residual SwiGLU block that begins as an identity map. A training-only key-point decoder reconstructs the document's key points from $g_i$ and is discarded after training. At query time, the query is carried in the uncompressed user-context prefix before each candidate document, and the document side is compressed into the gist states. The Joint Selector in Equation~\eqref{eq:selector-promptset-sequence} has no separate query position and reads only the identifier and gist positions. New tokens are seeded with meaningful vectors rather than at random: gist and selection tokens from high-frequency words, document identifiers from their ordinal numerals, and grade tokens from their bin numerals.

Compression to a few slots can collapse, leaving a state that carries no document information. The training objective therefore adds two auxiliary losses. The reconstruction loss trains this decoder; if it cannot regenerate the key points, the loss penalizes it, so the state must retain document content,
\begin{equation}
\mathcal L_{\mathrm{points}}
=-\frac{1}{|\mathcal P|}\sum_{(i,t)\in\mathcal P}
\log p\!\left(v_{i,t}\mid g_i,v_{i,<t}\right),
\label{eq:selector-points-loss}
\end{equation}
where $\mathcal P$ is the set of key-point token positions and $v_{i,t}$ is the $t$-th key-point token of document $i$. A grade loss predicts $K$ coarse document grades from the same state,
\begin{equation}
\mathcal L_{\mathrm{grade}}
=\frac{1}{K}\sum_{k=1}^{K}\operatorname{CE}\!\left(\hat c_i^{(k)},c_i^{(k)}\right),
\label{eq:selector-grade-loss}
\end{equation}
where $\hat c_i^{(k)}$ is the predicted distribution over bins for dimension $k$ and $c_i^{(k)}$ is the gold bin. These grades give the Joint Selector coarse comparison signals across candidates, and because the selector uses the encoder's predicted grades in both training and serving, the inputs do not shift between the two. Gold grades supervise only the grade loss and are never passed to the selector.

\paragraph{Joint Selector.}
\label{subsec:promptset}
The Joint Selector chooses a set, not a per-document ranking. Whether a candidate belongs depends on which other candidates are present, because two documents can cover the same point or contradict each other. It therefore reads the whole pool in one pass. Each of the $M$ candidates contributes a block of five input positions. Its identifier embedding $e_i$ comes first, followed by its four Gist states $g_{i,1},\ldots,g_{i,4}$. The selection token $u_{\mathrm{sel}}$ contributes the final position. Figure~\ref{fig:gistrank}(b) shows the resulting $5M+1$-position input sequence
\begin{equation}
 \mathbf X=[e_1,g_{1,1},\ldots,g_{1,4},\;\ldots,\;e_M,g_{M,1},\ldots,g_{M,4},\;\operatorname{Emb}(u_{\mathrm{sel}})].
 \label{eq:selector-promptset-sequence}
\end{equation}
Each $e_i$ adds the embedding of document identifier token $u_i$ to the embeddings of the five predicted grades. The Gist states represent the document content without including its full text. We compute the identifier embedding as
\begin{equation}
\begin{aligned}
 e_i={}&\operatorname{Emb}(u_i)+\operatorname{Emb}(u^{\mathrm{util}}_{\hat b_i^{(\mathrm{util})}})+\operatorname{Emb}(u^{\mathrm{cov}}_{\hat b_i^{(\mathrm{cov})}})
+\operatorname{Emb}(u^{\mathrm{auth}}_{\hat b_i^{(\mathrm{auth})}})\\
&+\operatorname{Emb}(u^{\mathrm{fresh}}_{\hat b_i^{(\mathrm{fresh})}})+\operatorname{Emb}(u^{\mathrm{qual}}_{\hat b_i^{(\mathrm{qual})}}),
\end{aligned}
\label{eq:selector-grade-fusion}
\end{equation}
where $g_i=[g_{i,1};\ldots;g_{i,4}]\in\mathbb R^{4\times1024}$ collects the four gist states of document $i$, $\hat b_i^{(k)}$ is the encoder's predicted bin for dimension $k$, and $\operatorname{Emb}(\cdot)$ is the embedding lookup.

The Joint Selector applies a fully visible bidirectional attention mask~\citep{vaswani2017attention} rather than a causal one. Each candidate must see the whole pool, and a causal mask would hide later candidates from earlier ones. The sequence is short enough for standard SDPA, so paged or flash attention kernels are unnecessary and are not used here. Let $h_\phi(\mathbf X)$ be the sequence of contextualized states. In Equation~\eqref{eq:selector-promptset-sequence}, the identifier of document $i$ occupies position $p_i=5(i-1)+1$. A linear keep head maps that contextualized state to a scalar logit
\begin{equation}
 \ell_i=\operatorname{keep\_head}\!\left([h_\phi(\mathbf X)]_{p_i}\right)\in\mathbb R.
 \label{eq:selector-keep-logit}
\end{equation}

One logit carries both membership and count. A sigmoid at temperature $T$ sums to a soft count, from which the set size follows,
\begin{equation}
 n_{\mathrm{soft}}=\sum_{i=1}^{M}\sigma\!\left(\ell_i/T\right),\qquad
 k=\operatorname{clamp}\bigl(\operatorname{round}(n_{\mathrm{soft}}),1,\min(B,M)\bigr),
\label{eq:selector-soft-count}
\end{equation}
where $B$ is the largest set the agent can consume. The selected set is the top-$k$ documents under the same logits. A fixed threshold would be unstable across queries of different difficulty, while the soft count adapts to each pool. Temperature is one during training, and a single global temperature is refit on held-out queries at serving.

\subsubsection[Distillation from the Set-Level Teacher]{Distillation from the Set-Level Teacher}
\label{subsec:selector-training-flow}

At serving time, the Gist Selector estimates the number of documents to retain and takes that many candidates in descending order of their keep logits. We train these logits on selections generated offline by the fixed set-level teacher in Section~\ref{subsec:set-level-teacher}. Given a query $q$ and a ranked pool $\mathcal C_q=(d_1,\ldots,d_M)$ of $M$ candidates, the teacher returns $K$ distinct candidate indices in generation order, $(o_1,\ldots,o_K)$, where $o_r$ is the index emitted at position $r$ and refers to document $d_{o_r}$. The indices define the target set $\mathcal G=\{o_1,\ldots,o_K\}$ and its size $K$. We supervise both membership and size, use the generation order as an auxiliary target within the set, and compare selected with unselected candidates to train the boundary used by top-$k$ selection. The student receives the query and candidates, and learns from the returned indices rather than the teacher's token probabilities.

We initialize the Gist encoder using the key-point reconstruction and grade prediction objectives, then train it jointly with the Joint Selector. For each query, the distillation objective includes the following losses.

\begin{itemize}
\item \textbf{Keep loss.} The keep loss gives each candidate a direct membership target. For candidate $d_i$, let $y_i=1$ if $i\in\mathcal G$ and $y_i=0$ otherwise, and let $\ell_i$ be its keep logit from Equation~\eqref{eq:selector-keep-logit}. We average binary cross-entropy over the pool,
\begin{equation}
\mathcal L_{\mathrm{keep}} = \frac{1}{M}\sum_{i=1}^{M}\operatorname{BCEWithLogits}(\ell_i,y_i),
\label{eq:selector-keep-loss}
\end{equation}
where $\operatorname{BCEWithLogits}$ computes binary cross-entropy directly from the logit and its binary label. It favors higher logits for $y_i=1$ and lower logits for $y_i=0$. The factor $1/M$ averages these contributions for the query.

\item \textbf{Count loss.} The keep loss supervises candidates individually, while the serving rule also depends on their aggregate count. We therefore fit the soft count from Equation~\eqref{eq:selector-soft-count} to $K$, the number of documents selected by the teacher, before rounding or clamping it. With sigmoid $\sigma$ and temperature $T=1$ during training, the count loss is
\begin{equation}
\mathcal L_{\mathrm{count}} = \operatorname{SmoothL1}\!\left(\sum_{i=1}^{M}\sigma(\ell_i/T),K\right).
\label{eq:selector-count-loss}
\end{equation}
Here the first argument is the sum of the candidates' fractional keep probabilities. Smooth L1 penalizes the error in the number of documents, rather than the error as a fraction of the pool. Because this sum is differentiable, the count loss can update the keep logits without differentiating through the inference decisions.

\item \textbf{Rank loss.} Membership and count do not distinguish two orderings of the same set. To retain the teacher's generation order as an auxiliary target, we compare the student logits $\ell_{o_r}$ and $\ell_{o_s}$ at teacher positions $r<s$. We give each pair a weight equal to the difference between its position discounts, with $\Delta_r=1/\log_2(r+1)$, and use the increasing function $\operatorname{softplus}(x)=\log(1+e^x)$ to penalize a higher score for the later document. The rank loss is
\begin{equation}
\mathcal L_{\mathrm{rank}} =
\frac{\sum_{1\le r<s\le K}(\Delta_r-\Delta_s)\operatorname{softplus}(\ell_{o_s}-\ell_{o_r})}
{\sum_{1\le r<s\le K}(\Delta_r-\Delta_s)}.
\label{eq:selector-rank-loss}
\end{equation}
Here the logit difference is positive when the student reverses the teacher's order, and the penalty increases with the size of that reversal. For the same logit difference, reversing the first two positions costs more than reversing two adjacent positions later in the list. The denominator normalizes by the total pair weight. We set this loss to zero when $K<2$.

\item \textbf{Separation loss.} Matching the order within $\mathcal G$ does not prevent an unselected document from displacing a selected one at the top-$k$ cutoff. To train this boundary, we compare every selected index $i\in\mathcal G$ with every unselected index $j\in\{1,\ldots,M\}\setminus\mathcal G$, irrespective of the teacher's generation order. The separation loss is
\begin{equation}
\mathcal L_{\mathrm{sep}} =
\frac{\sum_{i\in\mathcal G}\sum_{j\notin\mathcal G}\operatorname{softplus}(\ell_j-\ell_i)}{K(M-K)},
\label{eq:selector-sep-loss}
\end{equation}
where $\ell_j-\ell_i$ is the unselected candidate's logit minus the selected candidate's logit. The penalty increases as this gap grows, encouraging all selected candidates to score above all unselected ones. If that ordering holds and $k=K$, top-$k$ recovers $\mathcal G$. The denominator averages the loss over the $K(M-K)$ pairs. We set this loss to zero when either group is empty.
\end{itemize}

The batch objective averages the per-query losses and combines them with the reconstruction and grade losses to keep the compressed representations informative. Grade dropout discourages the joint model from relying solely on grade features. Distillation is the final training step for the Gist Selector. At serving time, it computes the logits in one joint pass and applies the soft-count and top-$k$ rule without the teacher, evaluator, or tutoring policy.

\section{Evaluation}
\label{sec:evaluation}

To validate the effectiveness of the proposed rubric-aligned pipeline, we conduct extensive offline and online experiments on Yuanbao Search, a large-scale commercial AI search engine.

\subsection{Experimental Setup}
\label{subsec:exp-setup}

\paragraph{Baselines.}
The online reference is the Yuanbao Search production stack: BM25-based query-dependent sentence extraction~\citep{robertson2009probabilistic} and a fine-tuned dense reranker, passing the top five documents to the generator. The offline comparisons evaluate the individual components. For the Labeler, we compare the zero-shot backbone, the SFT teacher trained on rubric-derived labels, the RL variants (accuracy-only, ranking-only, and both), and the full method with residualization and adaptive fusion. For retrieval, we compare the full utility-aligned encoder with Retrieval-Base, the zero-shot Qwen3-Embedding-0.6B checkpoint. For ranking, the baseline is Qwen2B-DynSum, the previous 2B production ranker on Yuanbao Search, trained with pairwise ranking, click modeling, position-bias correction~\citep{zou2022large,luo2024unbiased}, and freshness features; we also compare Vanilla Gist compression, FineGist (segment-level Gist with per-layer KV), FineGist-KV (hierarchical KV reuse without adapters), FineGist-KV + Adapter (the full configuration), and the full-document Qwen3-4B upper bound.

\paragraph{Datasets.}
We train the pipeline on real production traffic from Yuanbao Search and on human annotations collected under the query-specific rubric. Evaluation relies only on held-out test sets that are disjoint from training. Rubric quality is measured on 2,000 held-out human-adjudicated pairwise set comparisons. The Labeler is evaluated on 1,816 held-out query groups with 21,113 documents. Retrieval is evaluated on five held-out query pools: Rand-121 (121 queries, 470K query--document pairs), Rand-1K (1,000 queries, 3.8M pairs), LongTail (449 queries with few relevant documents, 1.6M pairs), Entity (707 queries with named entities, 2.7M pairs), and English (276 queries, 780K pairs). Ranking is evaluated on a held-out test split of 20K queries (198K pairs). The offline comparisons of set selection use the same query and candidate pool for each method. For end-to-end evaluation, we run A/B tests on a portion of production traffic and collect blind side-by-side human judgments on 1,000 sampled queries. To keep the evaluation stable and comparable, all variants are compared on the same fixed held-out sets, offline metrics are averaged over query groups, and online gains are reported only when they pass a significance test ($p<0.05$).

\paragraph{Metrics.}
The stages are judged at different levels. Rubric quality is measured by pairwise agreement between the Rubric-Conditioned Evaluator's verdict and human verdicts on held-out set comparisons. The end-to-end metric is the human side-by-side Good--Same--Bad (GSB) score~\citep{zheng2023llmjudge,chiang2024arena}, defined as $\Delta\mathrm{GSB}=(N_{\mathrm{Good}}-N_{\mathrm{Bad}})/(N_{\mathrm{Good}}+N_{\mathrm{Same}}+N_{\mathrm{Bad}})$, where $N_{\mathrm{Good}}$, $N_{\mathrm{Same}}$, and $N_{\mathrm{Bad}}$ count the comparisons in which the system is better, comparable, or worse. Labeler and ranking report the positive--negative ratio (PNR), the ratio of correctly ordered to incorrectly ordered document pairs for the same query, following \citet{yuanbao2027utility}; PNR is micro-averaged over query groups. For the Labeler, only the predicted utility $\hat U_\psi(q,d)$ is scored; the four auxiliary fields are training targets. Retrieval reports Recall@1K, the fraction of pooled candidates with predicted utility at least $\tau_{\mathrm{eval}}$ in the top $1{,}000$; because the judgments come from the frozen Labeler, it measures agreement with the teacher. DeepSeek-V4-Flash evaluates the selected sets against the query-specific rubric (Section~\ref{subsec:pe-judge}).

\paragraph{Implementation.}
The Labeler is distilled from a Qwen3.5-122B-A10B teacher. SFT uses Adam with learning rate $2\times10^{-5}$, weight decay $0.01$, gradient clipping $1.0$, batch size $512$, and three epochs; inputs and targets are capped at $8{,}192$ and $2{,}048$ tokens. RL uses a learning rate of $10^{-6}$ and draws eight rollouts per document, with angle bounds $\vartheta_{\min}=0$ and $\vartheta_{\max}=1.3$ ($\cos\vartheta_q\ge\cos 1.3\approx0.27$). The RL corpus contains multiple candidate documents per query. Training uses full overlap subtraction and a listwise-loss weight of 0.2. The retriever is a Qwen3-Embedding dual encoder with a single-vector EOS branch and a multi-vector branch that appends 8 query and 32 document aggregation tokens, each projected to 64 dimensions and scored with mean MaxSim. The ranker is a Qwen3-4B decoder with five heads; its FineGist memory uses $K_{\mathrm{G}}=102$ gist tokens, $G_{\mathrm{KV}}=8$ layer groups over 36 layers, and adapters with bottleneck $d_{\mathrm{bn}}=64$. The layer groups reduce per-document storage by $4.5\times$ over per-layer caches, and together with the $30\times$ token reduction they reduce each document's KV footprint by about $135\times$. CPT inserts $K_{\mathrm{G}}=102$ gist tokens with freshly initialized embeddings, runs for 1.2 epochs over a large-scale text corpus, and uses a two-layer reconstruction decoder with hidden size $1{,}024$ trained from scratch. The four CPT objectives are mixed at ratios of LM continuation $35\%$, reconstruction $35\%$, query generation $20\%$, and summarization $10\%$, with equal loss weight within their respective batches. The set-level teacher uses Qwen3-14B with SFT followed by ATO. Its advantage mixing weight is $\lambda=0.7$, with hint thresholds $\tau_{\mathrm{low}}=3$ and $\tau_{\mathrm{high}}=6$ on the evaluator's reward scale. The Gist Selector uses a 0.6B Qwen3 backbone. The first 20 layers and an ExitAdapter form the encoder, and a copy of the last eight layers forms the Joint Selector. The encoder compresses each of the top 50 ranked candidates to four 1,024-dimensional states and predicts grade bins of sizes 6, 5, 6, 4, and 4 for utility, coverage, authority, freshness, and quality. The Joint Selector learns from teacher selections.

\subsection{Online Experiments}
\label{subsec:online-eval}
\label{subsec:overall-evaluation}

We deploy each pipeline component independently on Yuanbao Search, with A/B testing on 5\% of production traffic over 14 days. Table~\ref{tab:online-main} reports the GSB lift of each component independently added to the production baseline. All three components yield significant gains ($p<0.05$).

\begin{table}[H]
\centering
\small
\caption{Incremental online A/B results (agent answer GSB lift). $^\ast$ marks $p<0.05$. Each row adds one component to the baseline, and Full pipeline deploys all three.}
\label{tab:online-main}
\begin{tabular}{@{}l@{\hspace{2.5em}}r@{}}
\toprule
\textbf{Configuration} & $\Delta$\textbf{GSB (\%)} \\
\midrule
Baseline & --- \\
+ Utility-aligned retrieval & +1.92$^\ast$ \\
+ Utility-aligned ranking & +4.89$^\ast$ \\
+ Utility-aligned selection & +6.85$^\ast$ \\
\midrule
Sum of lifts & +13.66 \\
Full pipeline & +11.30 \\
\bottomrule
\end{tabular}
\end{table}

Selection provides the largest gain ($+6.85\%$), because set-level supervision directly targets the evidence set passed to the agent, which the end-to-end evaluation measures. Ranking adds $+4.89\%$ through rubric-aligned five-head scoring and FineGist compression. Retrieval contributes $+1.92\%$; while modest, its impact is cost-effective since the utility-aligned Qwen3-Embedding-0.6B retriever adds negligible inference cost and its rubric-aligned training propagates higher-quality candidates to all downstream stages. The sum of individual lifts ($+13.66\%$) exceeds the end-to-end net gain ($+11.30\%$) by $+2.36$ percentage points. This gap reflects overlap among the three components, which are trained toward the same rubric-aligned objective so their benefits are not strictly additive. The $+11.30\%$ net gain is the actual improvement experienced by end users.

\subsection{Component Effectiveness}
\label{subsec:analysis-experiments}

This subsection analyzes the five components in pipeline order, starting with the rubric that defines the supervision target and the Labeler that produces it, then retrieval, ranking, and selection.

\subsubsection{Rubric Quality}
\label{subsubsec:rubric-validity}

To evaluate the effectiveness of the rubric design, we isolate its components and measure their contribution to agreement with human verdicts. We use 2,000 held-out pairwise set comparisons. Each sample contains a query, two candidate sets, and a human verdict judged on utility, time-sensitivity, authority need, and freshness need; both sets are scored by the evaluator under the same prompt and decoding settings used in training. In Table~\ref{tab:rubric-ablation}, w/o criterion weights replaces the criterion weights with uniform weights, w/o multi-model replaces the multi-model construction with a single model, w/o fine sub-criteria removes the fine sub-criteria, and w/o negative criteria removes the negative criteria. No rubric lets the evaluator score documents directly without a rubric.

\begin{table}[H]
\centering
\caption{Rubric component ablation. Agreement is the share of held-out pairwise comparisons where the evaluator's verdict matches the human verdict. $\Delta$ is the change from the full rubric in percentage points. w/o removes the named component, and No rubric lets the evaluator score without a rubric.}
\label{tab:rubric-ablation}
\small
\begin{tabular}{@{}lcc@{}}
\toprule
\textbf{Setting} & \textbf{Agreement} & $\Delta$ \\
\midrule
Full rubric & 79.3\% & --- \\
w/o criterion weights & 79.0\% & -0.3 \\
w/o multi-model & 77.7\% & -1.6 \\
w/o fine sub-criteria & 74.3\% & -5.0 \\
w/o negative criteria & 72.8\% & -6.5 \\
No rubric & 68.7\% & -10.6 \\
\bottomrule
\end{tabular}
\end{table}

From Table~\ref{tab:rubric-ablation}, we have two observations. First, every component is effective. Removing negative criteria lowers agreement by 6.5 points, the largest drop, because factual and inter-document conflicts are a hard veto for human evaluators. Removing fine sub-criteria lowers it by 5.0 points, because they turn an abstract criterion into explicit evidence checks. Replacing the multi-model construction with a single model lowers it by 1.6 points, because a single model misses facets that another answer model supplies. Using uniform criterion weights lowers it by only 0.3 points, because weights mainly reduce scoring tokens and latency. Second, the full rubric reaches 79.3\% pairwise agreement. This may sound low, but a case study of the remaining roughly 21\% disagreement classifies each case into mutually exclusive categories. Roughly 7\% are genuine misses, where the rubric fails to capture a requirement such as authority or completeness. 4\% are queries with ambiguous intent, where either set is defensible. 10\% are cases where neither set strictly satisfies the query, so the human verdict reflects partial or indirect support rather than a clear preference. Only the 7\% genuine misses are rubric failures, and the other two bound what any automatic judge can recover from the pair alone.

\subsubsection{Labeler Quality}
\label{subsubsec:labeler-accuracy}
\label{subsec:label-experiments}

The Labeler supplies utility targets for retrieval and ranking. We test whether the supervised teacher orders documents better than the zero-shot backbone, and whether the RL objectives improve the ordering further. All variants share the same backbone and the same held-out query groups. Training uses the continuous utility, whereas evaluation quantizes the reference and predicted utility onto the four-level label $l(q,d)$, with cut points calibrated against annotator usage. Documents are ordered by the predicted utility $\hat U_\psi(q,d)$ before quantization. We compare six configurations on PNR over same-query document pairs with different reference labels, namely the zero-shot backbone, the SFT teacher, accuracy-only RL, ranking-only RL, accuracy plus ranking, and the full method with residualization and adaptive fusion. PNR is computed on 1,816 held-out query groups (21,113 documents), and relative changes use SFT as the reference.

\begin{table}[!ht]
\centering
\caption{Labeler PNR on held-out query groups. PNR is the ratio of correctly ordered document pairs to incorrectly ordered pairs for the same query, and higher is better. $\Delta$ is the relative change from the supervised fine-tuning (SFT) teacher.}
\label{tab:labeler-results}
\small
\begin{tabular}{@{}lcc@{}}
\toprule
\textbf{Configuration} & \textbf{PNR} & $\Delta$ vs SFT \\
\midrule
Zero-shot backbone & 2.61 & -44.2\% \\
SFT teacher & 4.67 & --- \\
Accuracy-only RL & 4.69 & +0.4\% \\
Ranking-only RL & 4.75 & +1.8\% \\
Accuracy + ranking & 4.82 & +3.3\% \\
Full method & 4.85 & +4.0\% \\
\bottomrule
\end{tabular}
\end{table}

As shown in Table~\ref{tab:labeler-results}, rubric-derived supervision is necessary. The zero-shot backbone sits $44.2\%$ below SFT in PNR. The RL objectives add gains on top of SFT: accuracy-only RL changes PNR by $+0.4\%$, ranking-only RL by $+1.8\%$, and the two together by $+3.3\%$. The full method, which combines residualization and adaptive fusion, reaches a PNR of $4.85$, which is $0.03$ above the accuracy-plus-ranking configuration ($4.82$) and $4.0\%$ above SFT ($4.67$). A paired BCa bootstrap over held-out query groups with 5,000 resamples gives a $95\%$ confidence interval of $[0.006,0.062]$ for the difference between the full method and accuracy-plus-ranking, which excludes zero ($p=0.017$) and shows that the improvement is statistically reliable. Accuracy-only RL barely moves PNR because its reward constrains absolute score values, which PNR does not measure; ranking-only RL improves ordering more, and combining the two rewards is stronger than either alone.

\subsubsection{Retrieval Performance}
\label{subsubsec:retrieval-loss-eval}

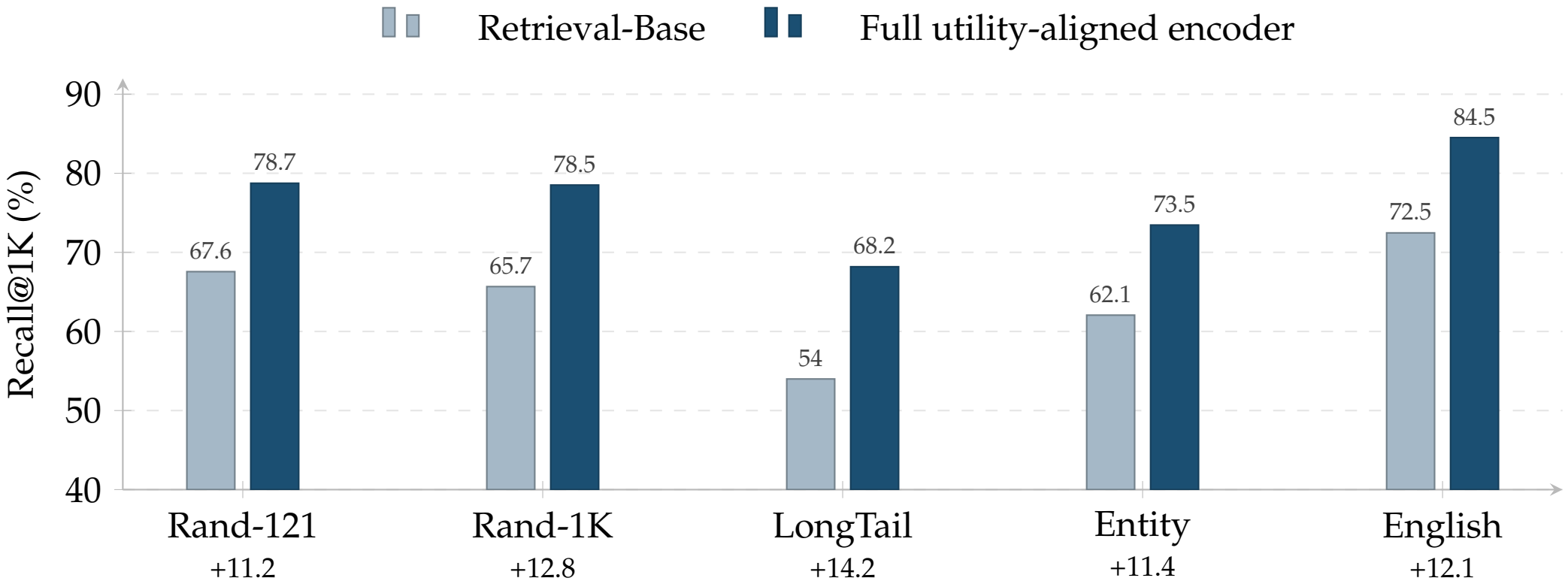
\begin{figure}[H]
\centering
\small
\begin{tikzpicture}
\definecolor{barBase}{HTML}{A5B8C7}
\definecolor{barFull}{HTML}{1B4F72}
\begin{axis}[
    width=0.95\linewidth, height=5.2cm,
    ybar=4pt, bar width=12pt,
    ymin=40, ymax=92, ytick distance=10,
    ylabel={Recall@1K (\%)}, ylabel style={font=\small},
    symbolic x coords={Rand-121,Rand-1K,LongTail,Entity,English},
    xtick=data,
    xticklabels={Rand-121\\{\scriptsize+11.2},Rand-1K\\{\scriptsize+12.8},LongTail\\{\scriptsize+14.2},Entity\\{\scriptsize+11.4},English\\{\scriptsize+12.1}},
    x tick label style={font=\small, align=center},
    ymajorgrids=true, grid style={draw=gray!20, dashed},
    axis x line=bottom, axis y line=left,
    axis line style={draw=gray!55}, tick style={draw=gray!55},
    legend style={font=\small, legend columns=3, at={(0.5,1.04)}, anchor=south, draw=none, column sep=1.4em},
    enlarge x limits=0.10,
]
\addplot[fill=barBase, draw=barBase!70!black, nodes near coords, nodes near coords style={font=\tiny, color=black!75, /pgf/number format/.cd, fixed, precision=1}] coordinates {(Rand-121,67.56) (Rand-1K,65.67) (LongTail,53.99) (Entity,62.06) (English,72.46)};
\addplot[fill=barFull, draw=barFull!80!black, nodes near coords, nodes near coords style={font=\tiny, color=black!75, /pgf/number format/.cd, fixed, precision=1}] coordinates {(Rand-121,78.74) (Rand-1K,78.51) (LongTail,68.18) (Entity,73.45) (English,84.51)};
\legend{Retrieval-Base, Full utility-aligned encoder}
\end{axis}
\end{tikzpicture}
\caption{Recall@1K on five held-out pools for Retrieval-Base (zero-shot Qwen3-Embedding-0.6B) and the full utility-aligned encoder. A pooled candidate is relevant when its Labeler-predicted utility reaches $\tau_{\mathrm{eval}}$. Recall@1K is the fraction of relevant candidates found in the top 1,000, averaged over query groups. The number under each pool gives the full encoder's gain over Retrieval-Base in percentage points. Gains are computed from unrounded values.}
\label{fig:retrieval-results}
\end{figure}

Retrieval determines which documents reach ranking and selection, so a document dropped at this stage cannot be recovered later. We compare the full utility-aligned encoder (Section~\ref{subsubsec:retrieval-finetuning}) with Retrieval-Base, the zero-shot Qwen3-Embedding-0.6B checkpoint. During fine-tuning, the frozen Labeler scores each candidate against its query, and scores at or above $u_+$ and at or below $u_-$ define the within-query positive and negative pools, respectively. Utility-weighted InfoNCE uses these pools and in-batch negatives, pairwise ordering compares documents within the positive pool, and candidate-distribution distillation uses the full candidate group, including documents between the two thresholds. Figure~\ref{fig:retrieval-results} reports Recall@1K on five held-out pools. A candidate counts as relevant when its predicted utility reaches $\tau_{\mathrm{eval}}$. Because relevance is defined by the frozen Labeler's predicted utility, these gains measure retention of rubric-derived utility judgments rather than human relevance.

The full encoder improves Recall@1K over Retrieval-Base on all five pools by $11.2$ to $14.2$ percentage points. LongTail shows the largest gain, from $53.99\%$ to $68.18\%$ ($+14.2$ points), followed by Rand-1K ($+12.8$ points). The gains are significant on all five pools under a paired $t$-test ($p<0.05$).

\subsubsection{Ranking Performance}
\label{subsubsec:ranking-effect}

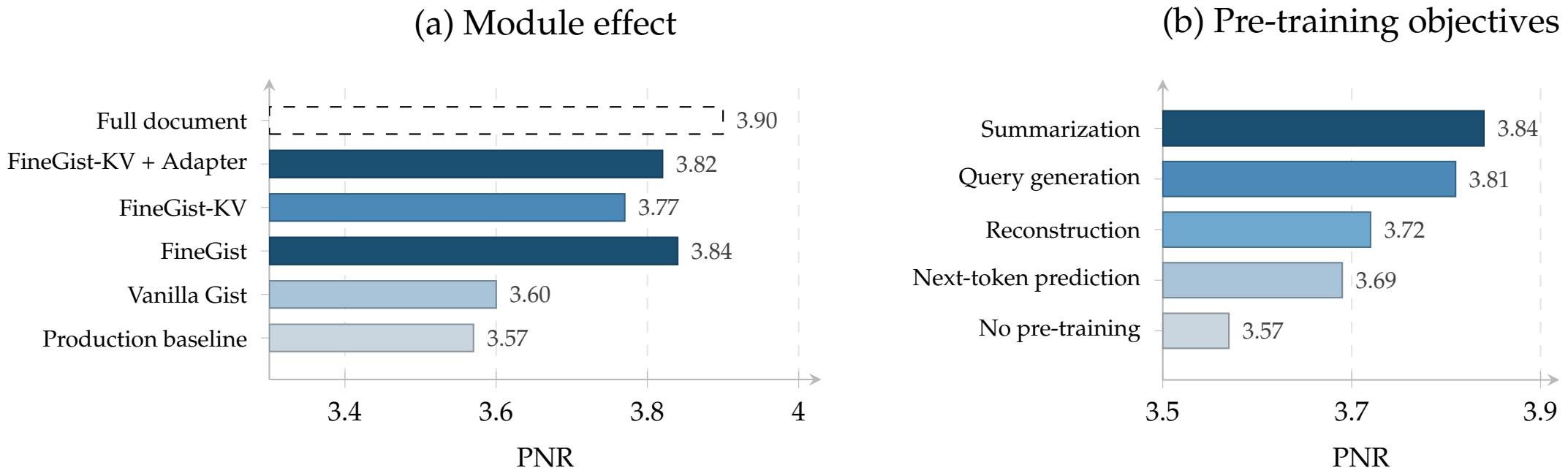
\begin{figure}[H]
\centering
\definecolor{barBase}{HTML}{C9D6DF}
\definecolor{barMid}{HTML}{A9C4D8}
\definecolor{barPre}{HTML}{6FA8CF}
\definecolor{barMid2}{HTML}{4A89B8}
\definecolor{barFull}{HTML}{1B4F72}
\begin{minipage}[t]{0.49\linewidth}
\centering
\begin{tikzpicture}
\begin{axis}[
  xbar, width=\linewidth-22pt, height=4.3cm, bar width=7pt,
  ymin=0.3, ymax=6.7,
  ytick={1,2,3,4,5,6},
  yticklabels={Production baseline, Vanilla Gist, FineGist, FineGist-KV, FineGist-KV + Adapter, Full document},
  yticklabel style={font=\tiny},
  xmin=3.3, xmax=4.03,
  xtick={3.4,3.6,3.8,4.0},
  xticklabel style={font=\scriptsize},
  xlabel={PNR}, xlabel style={font=\scriptsize},
  xmajorgrids=true, grid style={draw=gray!20, dashed},
  axis x line=bottom, axis y line=left,
  axis line style={draw=gray!55}, tick style={draw=gray!55},
  nodes near coords,
  nodes near coords style={font=\tiny, color=black!75, /pgf/number format/.cd, fixed, precision=2, zerofill},
  enlarge y limits=0.04,
  title={(a) Module effect}, title style={font=\small},
]
\addplot[fill=barBase, draw=barBase!70!black, bar shift=0pt] coordinates {(3.57,1)};
\addplot[fill=barMid, draw=barMid!70!black, bar shift=0pt] coordinates {(3.60,2)};
\addplot[fill=barFull, draw=barFull!80!black, bar shift=0pt] coordinates {(3.84,3)};
\addplot[fill=barMid2, draw=barMid2!70!black, bar shift=0pt] coordinates {(3.77,4)};
\addplot[fill=barFull, draw=barFull!80!black, bar shift=0pt] coordinates {(3.82,5)};
\addplot[fill=white, draw=black, dashed, bar shift=0pt] coordinates {(3.90,6)};
\end{axis}
\end{tikzpicture}
\end{minipage}
\hfill
\begin{minipage}[t]{0.49\linewidth}
\centering
\begin{tikzpicture}
\begin{axis}[
  xbar, width=\linewidth-62pt, height=4.3cm, bar width=9pt,
  ymin=0.3, ymax=5.7,
  ytick={1,2,3,4,5},
  yticklabels={No pre-training, Next-token prediction, Reconstruction, Query generation, Summarization},
  yticklabel style={font=\tiny},
  xmin=3.5, xmax=3.92,
  xtick={3.5,3.7,3.9},
  xticklabel style={font=\scriptsize},
  xlabel={PNR}, xlabel style={font=\scriptsize},
  xmajorgrids=true, grid style={draw=gray!20, dashed},
  axis x line=bottom, axis y line=left,
  axis line style={draw=gray!55}, tick style={draw=gray!55},
  nodes near coords,
  nodes near coords style={font=\tiny, color=black!75, /pgf/number format/.cd, fixed, precision=2, zerofill},
  enlarge y limits=0.05,
  title={(b) Pre-training objectives}, title style={font=\small},
]
\addplot[fill=barBase, draw=barBase!70!black, bar shift=0pt] coordinates {(3.57,1)};
\addplot[fill=barMid, draw=barMid!70!black, bar shift=0pt] coordinates {(3.69,2)};
\addplot[fill=barPre, draw=barPre!70!black, bar shift=0pt] coordinates {(3.72,3)};
\addplot[fill=barMid2, draw=barMid2!70!black, bar shift=0pt] coordinates {(3.81,4)};
\addplot[fill=barFull, draw=barFull!80!black, bar shift=0pt] coordinates {(3.84,5)};
\end{axis}
\end{tikzpicture}
\end{minipage}
\hfill
\caption{Ranking results. PNR is the ratio of correctly ordered document pairs to incorrectly ordered pairs for the same query, and higher is better. (a) PNR of the production baseline, Vanilla Gist, and the FineGist variants; the unfilled bar is the uncompressed Qwen3-4B ranker. (b) PNR as the continual pre-training (CPT) objectives are added one at a time. The production baseline is Qwen2B-DynSum, the previous 2B production ranker. Here FineGist uses per-layer KV, FineGist-KV adds hierarchical KV reuse without adapters, and FineGist-KV + Adapter is the full configuration. Both panels use the FineGist protocol.}
\label{fig:ranking-results}
\end{figure}

The ranker must place useful documents near the top of a candidate list within the latency budget. FineGist encodes each document into a set of gist tokens and stores their KV cache offline, so the ranker can score many candidates without re-encoding documents. We examine whether the compressed representation preserves ranking quality, which pre-training objectives contribute to it, and what serving cost the compression incurs. We compare the Qwen2B-DynSum production baseline, Vanilla Gist-4B, FineGist-4B, FineGist-KV (hierarchical KV reuse without adapters), and FineGist-KV + Adapter (the full configuration), with the uncompressed Qwen3-4B ranker as the quality upper bound. We add the four CPT objectives one at a time on the same pre-training corpus with the Qwen3-4B backbone, and measure PNR after the same ranking SFT. Figure~\ref{fig:ranking-results} reports the module comparison and the CPT ablation.

Figure~\ref{fig:ranking-results} reports two results. Figure~\ref{fig:ranking-results}(a) shows that the ranking gain comes from the segment-level, multi-task model rather than from compression alone. Vanilla Gist reaches a PNR of $3.60$, only $0.03$ above the production baseline ($3.57$), while FineGist reaches $3.84$, which is $+7.6\%$ over the baseline and $+0.24$ over Vanilla Gist. The uncompressed Qwen3-4B upper bound is $3.90$, so compression costs $0.06$ PNR ($1.5\%$). The same recipe at 2B reaches only $3.42$, below the baseline, so we use the 4B backbone. Figure~\ref{fig:ranking-results}(b) shows that every pre-training objective contributes. Starting from $3.57$ without CPT, next-token prediction adds $0.12$, reconstruction adds $0.03$, query generation adds $0.09$, and summarization adds $0.03$, reaching $3.84$. The compressed representation is latency-competitive with the 2B production baseline. FineGist runs $3\%$ slower than the 2B baseline because its ranker is 4B, even though document-side prefill falls to $0.12\times$ of the full-document ranker. FineGist-KV runs $2\%$ faster than the 2B baseline at $3.77$ PNR, which is $0.07$ PNR below FineGist. Adding the layer-specific adapters recovers quality to $3.82$ while running $1\%$ faster than the 2B baseline. FineGist-KV + Adapter reduces document-side KV storage by $135\times$, through hierarchical KV reuse together with token compression, while the adapters recover the quality lost by sharing KV across layers.

\subsubsection{Reinforced Selector Analysis}
\label{subsec:set-label-experiments}

Selection is the final stage of the cascade and determines which documents reach the generator. We compare the set-level teacher with the production Base selector, rejection fine-tuning (RFT)~\citep{yuan2023scaling}, and Rank4Gen~\citep{Rank4Gen} on the same queries and ranked candidate pools. The set-level teacher uses Qwen3-14B, initialized by SFT on rubric-guided selections and refined with ATO, with $\tau_{\mathrm{low}}=3$, $\tau_{\mathrm{high}}=6$, and $\lambda=0.7$ in Equations~\eqref{eq:set-teacher-hint} and \eqref{eq:set-teacher-joint-advantage}. Base is the production selector deployed on Yuanbao Search, which scores documents pointwise and then applies submodular diversity re-ranking. RFT treats the highest-scoring sampled set as a supervised target, and Rank4Gen is a published set selector. DeepSeek-V4-Flash scores each selected set against the query-specific rubric. Table~\ref{tab:selection-main} reports Utility, the overall set score, together with Authority, Freshness, Conflict, and Coverage. Conflict is reported as a conflict-free score, and higher is better in every column.

\begin{table}[H]
\centering
\caption{Offline comparison of the set-level teacher and selection baselines. DeepSeek-V4-Flash scores the selected sets. Utility is the overall set score, and the other columns are rubric dimension scores. Conflict is reported as a conflict-free score, and higher is better in every column.}
\label{tab:selection-main}
\small
\setlength{\tabcolsep}{3.5pt}
\renewcommand{\arraystretch}{1.08}
\begin{tabular}{@{}lccccc@{}}
\toprule
\textbf{Method} & \textbf{Utility} & \textbf{Authority} & \textbf{Freshness} & \textbf{Conflict} & \textbf{Coverage} \\
\midrule
Base & 9.45 & 9.64 & 9.81 & 9.76 & 9.46 \\
RFT & 9.51 & 9.28 & 9.45 & 9.10 & 9.23 \\
Rank4Gen & 9.32 & 8.64 & 7.40 & 9.25 & 8.91 \\
\midrule
\rowcolor{black!6}
\textbf{Teacher (SFT + ATO)} & \textbf{9.81} & \textbf{9.74} & \textbf{9.90} & \textbf{9.91} & \textbf{9.73} \\
\bottomrule
\end{tabular}
\end{table}

Table~\ref{tab:selection-main} shows that the teacher achieves the highest score in every column, with Utility $9.81$, Authority $9.74$, Freshness $9.90$, Conflict $9.91$, and Coverage $9.73$. Base is second on Authority, Freshness, Conflict, and Coverage, while RFT is second on Utility ($9.51$) but below Base on all four rubric dimensions. Rank4Gen has the lowest Authority, Freshness, and Coverage, although its Conflict score ($9.25$) exceeds RFT ($9.10$). These results show that rubric-aligned teacher training improves set-level utility and all reported evaluation dimensions over the production selector and the two selection baselines. These offline scores isolate selection under a fixed query and candidate pool. Section~\ref{subsec:online-eval} reports the production A/B results separately.

\par
\ifdim\dimexpr\pagegoal-\pagetotal\relax<13\baselineskip
  \newpage
\fi
\section{Conclusion}
\label{sec:conclusion}

In this work, we developed Yuanbao Search, a search engine that retrieves and assembles evidence for LLM agents. Ranking documents by individual relevance can put several sources that repeat the same facts at the top while leaving parts of the query unanswered. To address this, we use a query-specific rubric to assess both the utility of individual documents and the evidence they provide together. The Labeler supplies document utility scores for training the retriever and FineGist ranker. FineGist compresses long documents and shares KV caches across layer groups, reducing per-document KV storage by a factor of about $135$. For set selection, rubric-based rewards train an offline teacher, and we distill its selections into the Gist Selector, which compares compressed candidates jointly at query time. Deployed in Yuanbao Search, the pipeline improves end-to-end answer quality by $11.30\%$ over the online production baseline.
\section*{Acknowledgement}
We sincerely appreciate all the engineers of Yuanbao Search for their contributions to the construction of the AI search system.

\bibliography{references}
\bibliographystyle{main}

\end{document}